\documentclass{aa}

\usepackage{graphicx}
\usepackage{float}
\usepackage{natbib}
\usepackage{scalerel}
\usepackage{booktabs}

\usepackage[table]{xcolor}

\usepackage{txfonts}
\usepackage[pdfencoding=auto,psdextra]{hyperref}
\hypersetup{
    colorlinks=true,
    linkcolor=blue,
    filecolor=magenta,      
    urlcolor=blue,
    citecolor=blue
}
\makeatletter
\renewcommand*\aa@pageof{, page \thepage{} of \pageref*{LastPage}}
\makeatother

\usepackage[utf8]{inputenc}

\usepackage[switch, modulo]{lineno}
              
\nolinenumbers

\renewcommand{\linenumbers}[0]{}

\usepackage{euclid}

\begin{document}
%
%

\title{ Ephsta: A pipeline for resolving blended stars in the era of Euclid and Roman follow-up microlensing observations.}


\author{Efstathia Natalia Rektsini\inst{1}}

\institute{Institut d'Astrophysique de Paris, UMR 7095, CNRS and Sorbonne Universit\'e, 98 bis boulevard Arago, 75014 Paris, France\\ \email{efstathia-natalia.rektsini@cnrs.fr}}

\abstract{Follow-up imaging exists for a few dozen microlensing events with Keck and hundreds with HST. Euclid has imaged thousands of historical events, and Roman will observe many more. With pixel scales of about $0.1''$, source and lens stars are mostly blended in both surveys.}
{We present Ephsta, an open source pipeline that fits one, two or $N$ point sources at the sub-pixel level, and test it on controlled simulations. This is the first of a series of papers dedicated to planetary mass measurements with Euclid.}
{Ephsta combines a grid search, a downhill-simplex (AMOEBA) optimisation, a trust-region reflective refinement, a Markov Chain Monte Carlo sampling of the posterior and separation profiles that reveal degenerate solutions. The number of stars is chosen with a $\chi^2$ criterion calibrated on isolated stars. The simulations are $13\times13$ pixel cutouts with an analytic point spread function (PSF) of full width at half maximum (FWHM) 1.8 pixels and a Euclid-like noise model.}
{With $\Delta\chi^2>9$, the false-positive rate on 50 isolated stars is 4\%. In 100 two-star events with separations of 0.1--3 pixels, the companion is detected in 85\% of the events: in 7 of 16 below 0.5 pixel ($0.28$ FWHM), in 73\% between 0.5 and 1 pixel, and in all beyond 1 pixel. Separation and flux ratio are jointly accurate to 15\% in 66\% of all events and in 85\% of those beyond 1 pixel. Near-degenerate solutions occur in 18 events, mostly below 0.9 pixel. In ten three-star systems, the three-star model is strongly preferred, and all parameters are recovered to within 15\% in eight.}
{In our simulations, Ephsta detects all companions beyond approximately $0.55$ FWHM; closer in, detection depends on the signal-to-noise ratio (S/N) and the flux ratio. Its performance is expected to scale with the PSF width and the S/N rather than with the pixel size alone. A larger sample including PSF-model errors is studied in the second paper of the series.}

\keywords{Gravitational microlensing, High resolution imaging, Photometry, Exoplanets}

\titlerunning{Ephsta: PSF fitting of blended source and lens stars in microlensing images.}

\authorrunning{E. N. Rektsini}

\maketitle

\section{\label{sc:Intro}Introduction}
Gravitational microlensing is a well established technique that allows us to detect planets around host stars regardless of their brightness, including faint and distant hosts. A detection occurs when a foreground lens star passes close to the line of sight to a background source star, and the lens's gravitational potential produces a time-variable magnification of the source \citep{paczynski86}. A planet orbiting the lens adds a short anomaly to the light curve \citep{mao91,gould92}. Since the effect does not depend on the light emitted by the lens, microlensing can detect planets around faint and distant hosts. The technique reaches its maximum  sensitivity to planets near or beyond the snow line, a region poorly probed by other techniques. Since the first planetary detection with this technique in 2003 \citep{bond04}, almost 300 planets have been detected, and this number is expected to grow rapidly with the Nancy Grace Roman Space Telescope (Roman) \citep{Penny2019}.

The microlensing light curve alone usually constrains the planet-to-host star mass ratio, while the mass, distance and orbital separation of the system can be derived either from the finite source effects or the microlensing parallax (if those are detected) or statistically with Galactic models. Another method to derive the planetary mass is to conduct high-angular resolution follow-up observations when the source and lens are separated enough to be comparable to the FWHM of the image. This way we can measure their separation and flux ratio with high precision, which allows us to derive constraints on the mass and distance of the lens \citep{Bhattacharya2018,vandorou20,Rektsini2024}. Furthermore, such observations are capable of resolving degeneracies in the original interpretation of events \citep{terry2022, Vandorou25,terry25}. As a result, this follow-up method has become essential for the construction of planetary mass-functions and exoplanet demographics studies via microlensing. 

The numerous high-angular resolution follow-up studies of microlensing events with Keck and HST over the last decade have helped us build pipelines \citep{bennett2024}, analysis frameworks \citep{thor} and standard statistical methods \citep{bh21} in order to derive the precise physical parameters of microlensing planetary events. Widely used tools include SExtractor \citep{bertin1996} for source extraction, DAOPHOT \citep{Stetson_1987} and DAOPHOT$\_$MCMC \citep{Terry_2021} for fitting source and lens parameters in Keck data, even though DAOPHOT is a photometric tool not developed for this purpose. Finally, the construction of effective PSF models (ePSF) \citep{anderson2000} and the MORIA pipeline \citep{bhadra2026you} have become indispensable in order to achieve high-precision astrometry for HST follow-up observations. So what is different here? 

\section{Mass-Measurements in the  New Microlensing Era}

The situation changes with the use of new space telescopes such as Euclid \citep{EuclidSkyOverview} and Roman \citep{spergel2015wide}. The Euclid Galactic Bulge Survey (EGBS) \citep{Q2-TP002} observed fields covering 4.8 deg$^2$ of the Galactic bulge, including thousands of historical microlensing events \citep{bozza25} and most of the future Roman Galactic Bulge Time Domain Survey (RGBTDS) footprint. Observations taken years before the Roman survey can already resolve a fraction of these events while Roman will also be conducting follow-up observations to all events inside the RGBTDS fields. Follow-up observations with such instruments are groundbreaking since, contrary to ground-based Adaptive-Optics facilities, now we can observe thousands of events in a few hours. These observations come with great new challenges as well.  The Euclid VIS instrument has a pixel scale of $\sim$0.1$''$ and a single broad band \citep{vis,EuclidSkyVIS}, so most source and lens pairs will be blended, non-isolated and without colour information. Their PSFs may also differ slightly, since the two stars are usually of different types. Similar issues will be faced with Roman as well since its wide-field camera has a pixel scale of $\sim$0.11$''$ and a single wide filter, F146, so the PSF model in both cases is colour-dependent. 

These are challenges that previous high-resolution follow-up studies did not face. The data volume also matters, testing different models (single source, binary lens, additional companions) on thousands of events is time-consuming, and the same events will often be observed by several telescopes. In order to maximise the scientific outcome of the Euclid and Roman microlensing surveys we need to acquire precise knowledge of the PSF models and to build fast and largely autonomous tools specialised in fitting stars in a sub-pixel level, that can combine follow-up observations from different instruments and in different observational bands. Finally, these tools should be capable to determine when the imaging data do not contain enough information to uniquely constrain the source and lens separation and total flux ratio. 

This work is the first of a series of three papers dedicated to the study and analysis of the EGBS fields for microlensing events. In this paper we present Ephsta, a new pipeline based on a source--lens fitting technique inspired by the method used by Christophe Alard in earlier AO follow-up studies \citep{vandorou20,Blackman2021}. Ephsta is built with a clean architecture, so it can analyse a large number of events, test different PSF models, and adapt to different targets and telescopes while remaining easy to validate. Here we focus on the description of the pipeline and present some examples to show the code's use and abilities in the ideal case where the PSF model is perfectly known. In the second paper of this series \citep{Rektsini2026} we use real EGBS data to generate a large sample of microlensing events, comparable to the detections expected by RGBTDS. We then apply Ephsta to study the effect of PSF-model errors on the accuracy and precision of the fits. Finally, the third paper of the series is a study dedicated to the EGBS PSF models; using EGBS and HST \citep{terry_hst} cross-matched stars we generate new models with chromatic information \citep{Natalia2026}.

The paper is organised as follows; We describe the numerical and statistical methods and the 1-, 2- and N-star models in Sect.~[\ref{code}]. We present the simulated event sample in Sect.~[\ref{sec:performance}] and we then demonstrate its behaviour on simulated VIS-like frames with an analytic PSF in Sect.~[\ref{results}]. We focus on its false-positive rate on isolated stars, its performance for two-star events as a function of separation and signal-to-noise, and we present an illustrative three-star example. We finally present our conclusions and future works in Sect.~[\ref{sec:conclusions}].

\section{Description of Ephsta} \label{code}

The main purpose of this code is to fit the microlensing source and lens separation and magnitudes. To achieve this we conduct a 1-star, 2-star or N-star fit to determine the exact positions and fluxes of each star. As a result we fit; a) the (x$_{\rm cg}$, y$_{\rm cg}$) coordinates of the stars photocenter, b) the separation $S$ between each star from the photocenter reference frame, c) their total flux ratio $\xi$, d) the angle between the bright star to faint star axis and the photocenter axis $\theta$, e) the total flux of the stars system $F$ and finally g) the local sky background value $B$.

We begin by creating a cutout frame of our target from the instrument's field image. In the case of Euclid's VIS instrument, we can create a cutout frame from the EGBS field frames using the EuclidExtractor tool available through the ESA Datalabs site \citep{Datalabscite} as part of the Euclid Q2 Data Release \citep{Q2cite}. We have also prepared Ephsta notebook versions adapted to run with the data products of the EuclidExtractor tool \footnote{https://github.com/not0lia/Ephsta-for-Euclid}. 

\begin{figure}
\begin{center}
\includegraphics[width=\columnwidth]{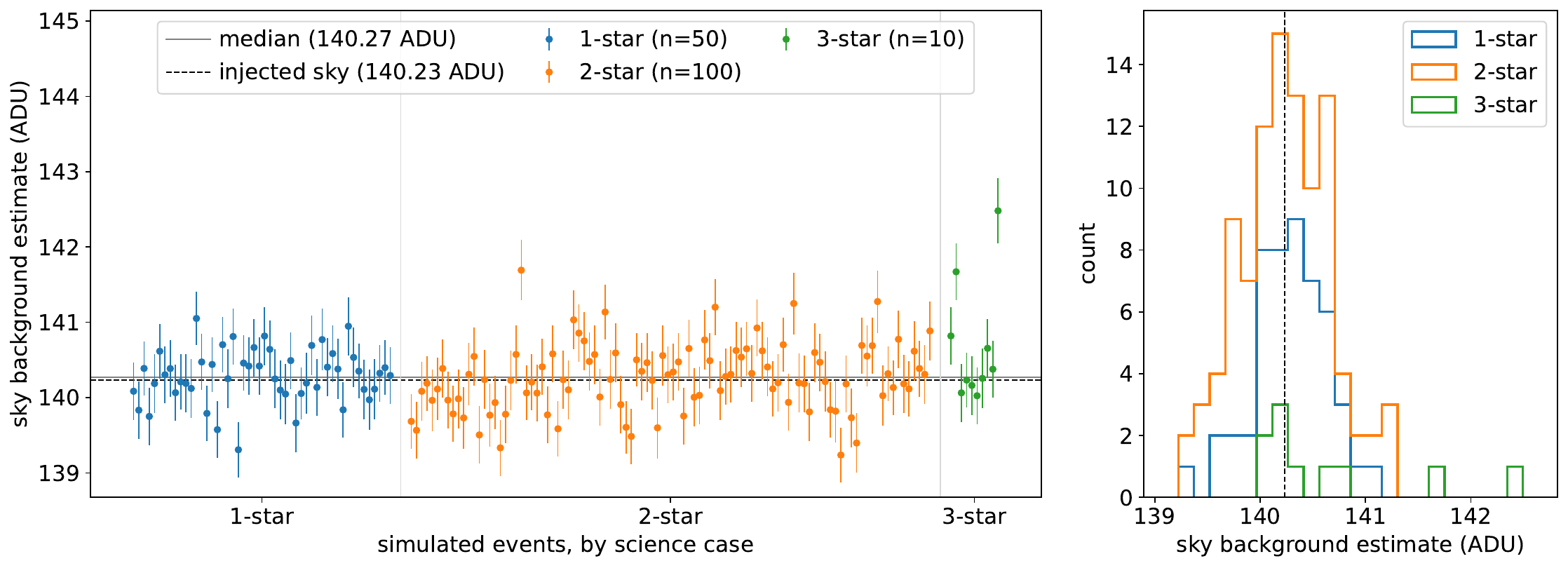}
\caption{Sky background estimates for each science case (left) and the distribution of all the events generated for all three sets (right). }
\label{fig:sky}
\end{center}
\end{figure}

The width size of the cutout is decided by the user but we recommend it to be between 50 and 80 pixels. The size of the initial cutout frame is important for the correct definition of the sky background initial value. Due to the extremely high crowdedness of the Galactic bulge fields we recommend the user to choose, later on, a smaller stamp size ($h_\mathrm{s}$) of the target to fit with Ephsta. In the case of Euclid, in addition to cutout science frames of the target for each dither, EuclidExtractor also provides the Euclid Q2 PSF model calculated for the target's quadrant position, the list of calibrated sources and the maps of the S/N and sky background, calculated by the VIS pipeline \citep{Q1_instrument}. We use this background map to calculate the mean background value to include in the initial model when fitting the source-lens system with Ephsta and we use the S/N map to estimate the accuracy and precision of the target for each dither. If we work on other instruments then we can use a sigma-clipping on the science frame for the background estimation. Fig.~\ref{fig:sky} shows the background values of all the simulated events of this study estimated using this method.

The first step of the Ephsta pipeline is to calculate the first estimates for the total flux $F$ and the photocenter coordinates (x$_{\rm P}$, y$_{\rm P}$). The advantage of calculating the position of the source and lens photocenter, their total flux and the local background is that now we can use these parameters as constraints and thus reduce the number of fitting parameters for the system. For the 2-star fit, this leaves only three independent parameters to fit; the separation $S$, the position angle $\theta$ and the total flux ratio $\xi$.

\begin{figure*}
\begin{center}
\includegraphics[angle=0,width=17cm]{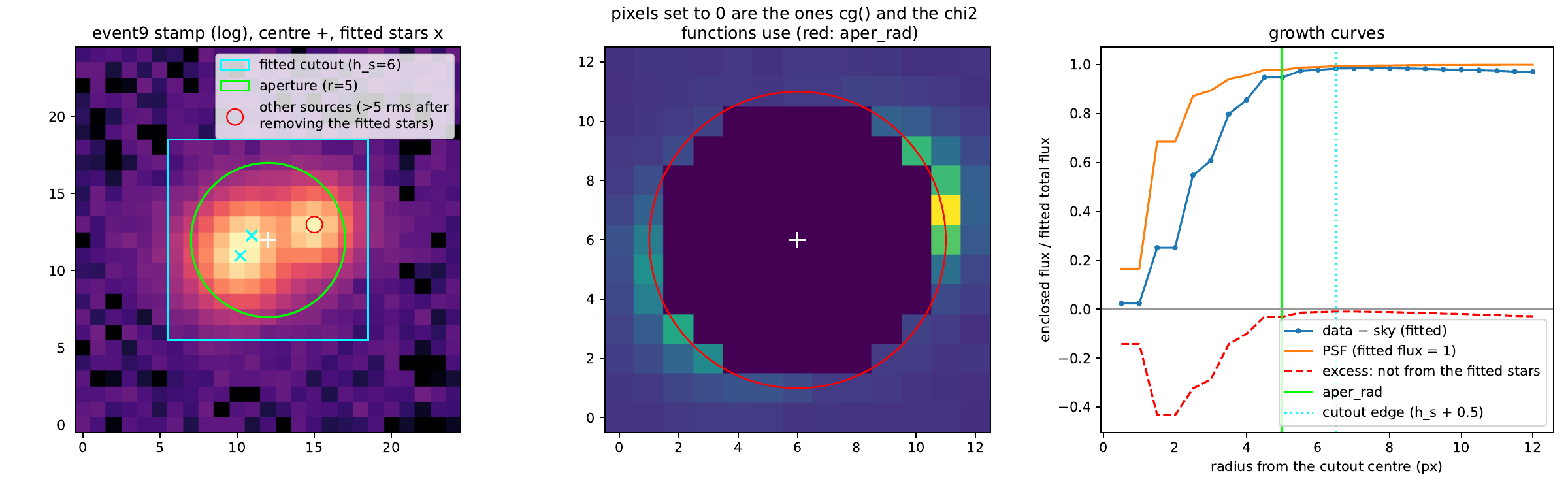}
\caption{Example of the fitted stamp (2-star fit) and aperture radius check for event 9 from the 3-stars set with $R_\mathrm{ap}$ = 5 pixels. The left panel shows the event cutout frame (25 $\times$ 25 pixels), the stamp of width size $h_\mathrm{s}$ = 6 pixel and its centre showed with a white cross. The source and lens star positions are presented by blue crosses and with red circle we show the third unrelated to the event star, included in the chosen aperture surface. In the middle panel we show the pixels of the stamp that are being used for calculating the photocenter, total flux and $\chi^2$. Finally, the right panel shows the growth of the flux curves as a function of pixel distance from the centre of the stamp. This is a typical example of a bulge image where the source and lens stars are contaminated by neighbour stars, unrelated to the microlensing event. If we fit only the 2 stars then Ephsta will try to fit the excess total flux, that is counting from the third star, in the sky background and the target, ending up by increasing their flux values.  }
\label{fig:cg}
\end{center}
\end{figure*}

To calculate the photocenter and total flux of the target we must define first the aperture radius inside which we will measure these parameters. The shape and the size of the aperture surface (aperture radius: $R_\mathrm{ap}$) is defined by the user and can be adapted to the needs of the target. It is important to use a precise surface that includes the entirety of the source–lens system without being contaminated by neighbouring  stars that might be in close proximity (Fig.~\ref{fig:cg}). Choosing an appropriate radius is also important because this aperture surface is also used later in the pipeline in the $\chi^2$ function (Eq.~\ref{eq:chi2}) used in the 2-star and 3-star fit with AMOEBA, TRF and MCMC. As we will explain in Sec.~\ref{sec:profile} we can run separation profiles for different $R_\mathrm{ap}$ and $h_\mathrm{s}$ values, which can help us decide on the final stamp size and aperture surface for an event's analysis.

Once the first estimates are calculated we continue with a grid search of the ($S,$ $\theta$, $\xi$) space to derive the best $\chi^2$ value using the downhill simplex method (AMOEBA). We define the ($S$, $\theta$, $\xi$) parameter space either by using known measurements from the light curve model of the event, or by using  trivial values, in which case it is preferable to use a larger grid. The first estimates of the photocenter, total flux and background usually contain small uncertainties due to the image noise but the real solution of the system should not be too far away from the initial guesses. Then, we use the best-fit solution of the grid search to perform a final $\chi^2$ non-linear optimisation on the full parameter space of the system in order to refine our best-fit solution. We use this best-fit solution as initial condition and we conduct a final fit using a constrained, gradient-based method (Trust-Region Reflective algorithm) and we study the uncertainties and confidence of this solution. Once we have verified the certitude of our solution we finally conduct a Markov-Chain Monte Carlo to derive the final parameter distributions.

\subsection{The \texorpdfstring{$N$}{N}-star system parametrisation} \label{sec:nstar_param}

For the 2-star fit, we use the photocenter coordinates $(x_{\rm cg}, y_{\rm cg})$ as a reference frame for the calculation of the stars parameters. For a blended system of $N>2$ point sources, we adopt star 1 as the reference star and describe each companion $i = 2, \dots, N$ relative to it via the $S_i$ separation , the $\theta_i$ position angle , and the $\xi_i$ flux ratio. The parameters of the model to fit are therefore the photocenter $(x_{\rm cg}, y_{\rm cg})$, the total flux $F$, and the $(S_i, \theta_i, \xi_i)$ space for each of the $N-1$ companions.

The flux ratio of each companion is defined as its fraction of the total system flux,
\begin{equation}
    \xi_i \equiv \frac{F_i}{F}, \qquad i = 2, \dots, N,
    \label{eq:flux_ratio_def}
\end{equation}
and by normalisation the reference star's own flux fraction follows directly,
\begin{equation}
    \xi_1 = 1 - \sum_{i=2}^{N} \xi_i .
    \label{eq:flux_ratio_star1}
\end{equation}
The flux of every star, including the reference, is then
\begin{equation}
    F_i = \xi_i\, F, \qquad i = 1, \dots, N.
    \label{eq:flux_general}
\end{equation}

The Cartesian offset of companion $i$ from the reference star follows from its separation and position angle,
\begin{equation}
    \Delta x_i = S_i \cos\theta_i, \qquad
    \Delta y_i = S_i \sin\theta_i, \qquad i = 2, \dots, N.
    \label{eq:offsets}
\end{equation}

The reference star's own position is not a free parameter: it is fixed by requiring the flux-weighted centroid of all $N$ stars to coincide with the observed photocenter, $\sum_i F_i \mathbf{r}_i / F = (x_{\rm cg}, y_{\rm cg})$. Solving this constraint for star 1's position gives
\begin{equation}
    x_1 = x_{\rm cg} - \sum_{i=2}^{N} \xi_i\, \Delta x_i, \qquad
    y_1 = y_{\rm cg} - \sum_{i=2}^{N} \xi_i\, \Delta y_i .
    \label{eq:star1_position}
\end{equation}
Every companion's absolute position then follows by adding back its offset from the reference star,
\begin{equation}
    x_i = x_1 + \Delta x_i, \qquad
    y_i = y_1 + \Delta y_i, \qquad i = 2, \dots, N.
    \label{eq:companion_position}
\end{equation}

For $N=2$ and $N=3$, Equations~\ref{eq:flux_general}--\ref{eq:companion_position} reduce exactly to the two- and three-star parametrisations used throughout this work. For $N=1$ the position of the single star will coincide with the position of the photocenter (Eq.~\ref{eq:star1_position}). 

\subsection{Reconstructed image model} \label{recon_image}

Given the geometric parameters described above and a given PSF model (Euclid VIS Q2,Roman PSF or other) PSF$(x,y)$ is normalised such that $ \rm \iint PSF(x,y)\,dx\,dy \approx 1$
, the noise-free model image at pixel $(m,n)$ for a system of $N$ point sources is
\begin{equation}
   \rm  I_{\rm model}[m,n] = B + \sum_{i=1}^{N} F_i\, PSF_i\bigl(m - x_i,\; n - y_i\bigr),
    \label{eq:model_image}
\end{equation}
where $B$ is the sky background level, $F_i$ and $(x_i, y_i)$ are star $i$'s flux and position as given by Eqs.~\ref{eq:flux_general}--\ref{eq:companion_position}. Since $x_i$ and $y_i$ are continuous (sub-pixel) quantities while $(m,n)$ indexes discrete pixels, PSF is evaluated at each pixel via spline interpolation of the discretely sampled PSF template, allowing each star to be placed at an arbitrary sub-pixel offset from the pixel grid.

\subsection{Likelihood and residuals} \label{chi2}

Inspired by previous works of \citep{horne1986optimal, naylor1998optimal} each pixel is weighted by the inverse variance of the model. This means that the goodness of fit between the model image (Eq.~\ref{eq:model_image}) and the observed image $I_{\rm obs}$ is quantified by a $\chi^2$ evaluated over a circular aperture $A$ of radius
$R_{\rm ap}$, chosen by the user, centered on the cutout: 
\begin{equation}
    A = \left\{ (m,n) \;:\; \sqrt{(m-h_s)^2 + (n-h_s)^2} \le R_{\rm ap} \right\},
    \label{eq:aperture}
\end{equation}
where $h_s$ is the (fixed) half-size of the cutout, also chosen by the user. For each pixel in the aperture, the noise variance is estimated from the observed counts themselves as: 
\begin{equation}
    \sigma^2[m,n] = g\, I_{\rm obs}[m,n] + \sigma_{\rm ron}^2,
    \label{eq:variance}
\end{equation}
where $g$ is the detector gain (e$^-$/ADU) and $\sigma_{\rm ron}$ is the read noise (in electrons). The $\chi^2$ is then defined as: 
\begin{equation}
    \chi^2 = \sum_{(m,n) \in A} \left( \frac{g \bigl[I_{\rm obs}[m,n] - I_{\rm model}[m,n]\bigr]}{\sigma[m,n]} \right)^{2}.
    \label{eq:chi2}
\end{equation}
In a similar way we also define the per-pixel residual as: 
\begin{equation}
    res[m,n] = \frac{g \bigl[I_{\rm obs}[m,n] - I_{\rm model}[m,n]\bigr]}{\sigma[m,n]}, \qquad (m,n) \in A,
    \label{eq:residual}
\end{equation}
such that $\chi^2 = \sum_{(m,n)\in A} res[m,n]^2$. The residual vector $\mathbf{r}$ of Eq.~\ref{eq:residual} is used directly by the gradient-based refinement step (TRF), while the scalar $\chi^2$ of Eq.~\ref{eq:chi2} is used by the simplex-based initial optimisation and refinement (AMOEBA) and by the MCMC log-likelihood,
$\ln \mathcal{L} = -\tfrac{1}{2}\chi^2$ (Sect.~\ref{sec:mcmc}).

\subsection{Numerical methods} \label{numerical}

Ephsta principally uses the downhill simplex method (Nelder--Mead, or AMOEBA) \citep{NelderMead1965} to search for the optimal solution, both for the grid search over $(S, \theta, \xi)$ and for the final refinement of the full parameter space of the system. This method uses function evaluations rather than derivatives to locate the optimum, exploring parameter space with a simplex, meaning a geometric figure defined by $N+1$ points in $N$ dimensions, where $N$ is the number of free parameters. At each step the simplex is reflected, expanded, or contracted in one or more directions, comparing the objective function's value at each new configuration in search of its lowest point. The algorithm terminates once it has converged onto a local or global minimum of the $N$-dimensional $\chi^2$ surface.

Because the problem we solve here is multidimensional, we cannot simply bracket a minimum to guard against degenerate solutions, as one could in one dimension. Instead, we supply an initial guess and let the algorithm find its way downhill from there. The $N$ additional vertices of the initial simplex are generated from the initial guess
$\boldsymbol{X}_0$ via
\begin{equation}
    \boldsymbol{X}_i = \boldsymbol{X}_0 + s_i\, \boldsymbol{e}_i, \qquad i = 1, \dots, N,
\end{equation}
where $\boldsymbol{e}_i$ is the $i$-th unit basis vector and $s_i$ is the characteristic length scale (step size) for parameter $i$. We use a different step size for each parameter (except the photocenter coordinates, which share one value), chosen by the user based on the target's grid best fit. As a general rule, these step sizes should not be too large, or the algorithm risks converging to a non-stationary point. Since our estimates of the photocenter, total flux, and sky background are expected to already be close to their true values (with the possible exception of the background in highly crowded fields), and since the grid search has already converged close to a local minimum by the time the final refinement begins, there is no reason to use large step sizes at either stage -- the objective is to refine an already-reasonable solution, not to search for a new one.

The Nelder--Mead method tolerates flat $\chi^2$ valleys and numerical noise well, since it explores parameter space geometrically rather than relying on derivatives that can become ill-behaved on such surfaces. This is precisely what allows it to keep operating in the highly blended regime ($S \ll 1$ pixel), where the $\chi^2$ surface is often flat or nearly degenerate along certain directions. However, this same tolerance can also harm the fit, like any numerical optimiser, AMOEBA can converge onto a non-stationary point by settling on one solution along a degenerate valley, and it is sensitive to the parameter scaling and initial simplex configuration used. A converged solution is therefore not guaranteed to be correct or unique, and the final refinement can converge to a false local minimum. To study this behaviour, we retain the full $\chi^2$ map of the grid search (discussed further in Sect.~\ref{results}), and we additionally refine the solution with a constrained, gradient-based method, the Trust-Region Reflective (TRF) algorithm \citep{branch1999subspace}, for an independent cross-check. TRF is available in Python via \texttt{scipy.optimize.least\_squares} (built on the MINPACK library), which we call with \texttt{method= "trf"}. We do not use this method for the grid search itself (though a user may choose to), but only for the final refinement of the full parameter set of the model. We use it here specifically to compare the two numerical methods, especially for the cases where source and lens are not resolved ($S < 1$ pixel).

\subsection{Markov Chain Monte Carlo posterior sampling} \label{sec:mcmc}

Neither AMOEBA nor TRF provide a statistically rigorous estimate of a parameter's uncertainty. AMOEBA is a purely geometric, derivative-free optimizer with no probabilistic interpretation, and while TRF's covariance matrix formally propagates to parameter uncertainties, this is only strictly valid in the Gaussian, locally-linear regime around the best fit, an assumption that breaks down precisely in the degenerate, highly-blended regime this work is most concerned with. We therefore add a third and final stage to the fitting pipeline, sampling the full posterior distribution of each system's parameters with Markov Chain Monte Carlo (MCMC), using the affine-invariant ensemble sampler of \citet{Goodman2010} as implemented in the \texttt{emcee} package \citep{foreman2013}.

\subsubsection{Reparametrisation}

The polar parametrisation of Sect.~\ref{sec:nstar_param}, in terms of separation $S_i$ and position angle $\theta_i$, is well suited to AMOEBA and TRF, both of which operate in a bounded neighborhood of an already-reasonable starting point. It is poorly suited to MCMC, however, because it possesses a coordinate singularity at $S_i = 0$; as $S_i \to 0$, a change $d\theta_i$ in position angle corresponds to a physical displacement $S_i\, d\theta_i \to 0$, so the Jacobian of the transformation between $(S_i, \theta_i)$ and Cartesian offsets vanishes at the origin. In this regime, which is common in this work since the highly blended case $S \ll 1$~pixel is of particular interest, sampling directly in $(S_i, \theta_i)$ produces poorly mixing chains and posterior distributions in $\theta_i$ that reflect this parametrisation artifact rather than genuine physical structure.

We therefore sample each companion's position in Cartesian offsets from the reference star using the same parameters defined in Eq.~\ref{eq:offsets}, which have no coordinate singularity at the origin. The remaining free parameters (photocenter, total flux, flux ratios, and sky background) are left unchanged. Posterior samples in $(\Delta x_i, \Delta y_i)$ are converted back to $(S_i, \theta_i)$ for reporting and comparison with the AMOEBA/TRF point estimates, via $S_i = \sqrt{\Delta x_i^2 + \Delta y_i^2}$ and $\theta_i = \arctan(\Delta y_i / \Delta x_i)$.

\subsubsection{Priors and likelihood}

Unlike AMOEBA and TRF, which enforce physical bounds via smooth penalty terms added to $\chi^2$ (chosen to remain differentiable, as required by gradient-based refinement), MCMC uses proper priors. We adopt uniform priors on every free parameter, bounded by windows around the AMOEBA or TRF-refined solution; the log-prior is zero for any parameter combination within these bounds, and equal to $-\infty$ otherwise. There is the option of using a Gaussian prior for cases where the source flux or/and the source-star separation are constrained by other observations. For systems of $N \ge 2$ stars, we further require a minimum separation $S_{\min}$ between every pair of stars, rejecting any sample for which some pair falls closer than this threshold; this prevents one star's position from collapsing onto another during sampling, which we find to be a further manifestation of the same false-convergence behaviour discussed for AMOEBA in Sect.~\ref{numerical}.

The priors are uniform in the separations $S_i$ and position angles $\theta_i$, not in
the sampled offsets $(\Delta x_i,\Delta y_i)$. A prior flat in $(\Delta x_i,\Delta y_i)$ corresponds to a density proportional to $S_i$, which in the blended regime, where the data mainly constrain the product of the flux ratio and $S_i^2$, would push the posterior towards wide and faint companions. We therefore add the logarithm of the Jacobian of the transformation, $-\sum_i \ln S_i$, to the log-posterior evaluated in Cartesian coordinates and we keep the alternative prior, flat in $(\Delta x_i,\Delta y_i)$, 
 as an available option.

In crowded fields, and with an imperfect PSF model, the best fit can have a reduced $\chi^2$ well above unity. This means that the pixel uncertainties of Eq.~\ref{eq:chi2} might underestimate the true scatter, and a likelihood $-\tfrac12\chi^2$ yields posteriors that are too narrow. We therefore rescale the uncertainties so that the best fit has a reduced $\chi^2$ of one: 
\begin{equation}
\ln\mathcal{L} = -\frac{\chi^2}{2s}, \qquad
s = \max\left(1,\ \frac{\chi^2_\mathrm{min}}{\nu}\right),
\end{equation}
where $\chi^2_\mathrm{min}$ is the lowest $\chi^2$ of the AMOEBA and TRF fits of the same model and $\nu=N_\mathrm{pix}-k$ the number of degrees of freedom ($k$ free parameters, $N_\mathrm{pix}$ pixels in the aperture). Since $s\geq1$, the likelihood is unchanged when the model describes the data to within the noise, which is the case for many of the simulations of Sect.~\ref{sec:performance} ($s\simeq1$). The log-posterior sampled by emcee is $\ln P=\ln\pi+\ln\mathcal{L}-\sum_i\ln S_i$, where $\ln\pi$ is the log-prior described above.


\subsubsection{Sampling}

For each system, we initialise the $N_{\rm walkers}$ number of walkers in a small Gaussian ball centered on the AMOEBA point estimate and/or TRF-refined solution, redrawing any walker that falls outside the prior, and advance the ensemble for $N_\mathrm{steps}$ steps. We estimate the integrated autocorrelation time $\tau$ of every sampled parameter and discard the first $3\,\tau_\mathrm{max}$ steps as burn-in, $\tau_\mathrm{max}$ being the longest of these times. A chain is considered converged when it is longer than $50\,\tau_\mathrm{max}$ (otherwise the first quarter of the chain is discarded and the chain is flagged). We report the acceptance fraction and $\tau$ of each chain, and take the median of the post-burn-in, flattened posterior as each parameter's point estimate, with its 16th--84th percentile range as the corresponding uncertainty. Seeding the walkers from the AMOEBA and from the TRF solutions gives consistent posteriors for the simulated events of this paper. For events where the $\chi^2$ surface has several separated minima, something that is expected to happen in real data, the chains may remain in the minimum they start from, which the separation profiles of Sect.~\ref{sec:profile} will reveal.

\subsection{Separation profiles}
\label{sec:profile}

A single optimisation, whether it is from AMOEBA or TRF, returns one point of the $\chi^2$ surface. In cases where the surface has a long, nearly flat valley, or several local minima, that point depends on the starting
values and on the path of the optimiser (Sect.~\ref{numerical}). This means that two fits of equally good data can return
very different separations, flux ratios and total fluxes. The grid $\chi^2$ map shows such valleys
only at the resolution of the grid. To show them directly, Ephsta computes the $\chi^2$
\emph{profile} of the separation,
\begin{equation}
\chi^2_\mathrm{p}(S) = \min_{x_\mathrm{cg},\,y_\mathrm{cg},\,F,\,\theta,\,\xi,\,B}\ \chi^2\left(S;\,x_\mathrm{cg},y_\mathrm{cg},F,\theta,\xi,B\right),
\label{eq:profile}
\end{equation}
i.e.\ for each separation $S$ on a grid, $S$ is held fixed and every other parameter is refitted.
For $N=3$ the profile is computed in $S_2$, the separation of the pair of interest, and the third
star's position and flux fraction are refitted as well. Each point of the profile is a TRF fit of
the penalty-free residuals of Eq.~\ref{eq:residual}, started from the best unconstrained fit and from the AMOEBA
solution with the companion placed at eight position angles, and from the solutions at the
neighbouring grid points; two final sweeps through the grid let a better solution found at one
separation propagate to its neighbours. As for the MCMC, solutions that bring two stars closer than
$S_\mathrm{min}$ are rejected.

We express the profile as
\begin{equation}
\Delta\chi^2_\mathrm{p}(S) = \frac{\chi^2_\mathrm{p}(S)-\chi^2_\mathrm{min}}{\max\left(1,\ \chi^2_\mathrm{min}/\nu\right)},
\label{eq:dprofile}
\end{equation}
where $\chi^2_\mathrm{min}$ is the lowest $\chi^2$ found and $\nu$ the number of degrees of freedom
($N_\mathrm{pix}$ pixels in the aperture minus the number of free parameters). The denominator
inflates the pixel errors when the best fit has a reduced $\chi^2$ above one, as happens with real
data and an imperfect PSF model; in the simulations of this paper it is close to one. The range
with $\Delta\chi^2_\mathrm{p}<1$ is the usual $1\sigma$ interval of $S$ ($\Delta\chi^2_\mathrm{p}<4$
for $2\sigma$). Recording the refitted $\xi$, $F$ and $B$ along the profile shows which parameters
the separation trades off against.

The shape of the profile classifies a fit at a glance. A single narrow minimum means that the
separation is set by the data. A long flat valley means that $S$ is degenerate with the flux ratio,
the total flux and the sky: for an unresolved pair only $\xi S^2$ could be constrained, and any single optimisation may stop anywhere along the valley.
Several minima mean that the optimiser can converge to either, depending on its start. A minimum at
the edge of the grid, or a sudden change of the refitted third star along the profile, indicates
that the companion is fitting another source or a residual structure rather than the close
companion, and that the allowed separation range should be restricted.

The profile also helps to choose the size of the fitted cutout, $h_s$, and the aperture radius,
$R_\mathrm{ap}$. Ephsta computes it for several $(h_s, R_\mathrm{ap})$ pairs cut from the same
frame and reports, for each, the number of pixels and the reduced $\chi^2$, the separation and flux
ratio at the minimum, the width of the $\Delta\chi^2_\mathrm{p}<1$ interval, the variation of $\xi$,
$F$ and $B$ across it, the local minima, and whether the fitted third star lies close to the edge of
the aperture. A larger aperture adds pixels, and so information, but in crowded fields it also adds
light from neighbouring stars and more PSF-model error. We therefore recommend the smallest setting
for which the sky and any third star remain stable along the profile, the minimum does not move onto
a neighbouring source, and the valley is not wider than with larger settings. When several exposures
of an event are available, comparing their profiles shows whether they disagree because the data
differ or because each fit stopped at a different point of the same valley.

Finally, the profile minimises over the other parameters while the MCMC posterior of $S$
integrates over them. When the data constrain the fit well the posterior follows
$\exp(-\Delta\chi^2_\mathrm{p}/2)$; separations inside the valley that the chains do not visit
reveal poor mixing (e.g.\ walkers confined to one of two minima), which the autocorrelation time
does not.

\subsection{Science cases} \label{sec:science_cases}

The number of point sources statistically preferred by the fit of -- one, two, or more stars -- maps directly onto distinct physical scenarios for a microlensing event, and motivates the three science cases that we are testing here. 

\paragraph{No lens detection (1-star fit).}
If the imaging data statistically favour a single point source over any resolved companion, no luminous lens is detected at the source's position. This outcome is consistent with two distinct physical scenarios: the lens may be a free-floating planet (FFP), unbound to any host star and therefore intrinsically dark at optical/near-infrared wavelengths \citep{kapusta2026}; or it may be a stellar remnant -- a white dwarf, neutron star, or black hole -- bound to no detectable luminous companion within the resolution and depth of the survey, as in the case presented by \citet{Blackman2021}. Imaging alone cannot distinguish between these two scenarios: both produce an identical observational signature (no second point source above the detection threshold), and doing so instead requires independent information from the event's photometric timescale, which depends on the lens mass, combined with additional constraints from the light curve model. The 1-star science case therefore tests Ephsta's ability to correctly reject a spurious companion detection and confirm a non-detection.

\paragraph{Source and lens detection (2-star fit).}
If the data instead favour two resolved point sources, we can interpret this as a detection of both the microlensing source and a luminous star, which could rule out the free-floating planet and dark remnant scenarios above, and establishing the lens as a directly detectable stellar object. This is the best-characterised and most extensively tested science case both in this work (Sect.~\ref{sec:performance}) and in the second companion paper \citep{Rektsini2026}, since it directly maps onto our accuracy and precision analysis of the recovered separation and flux ratio between source and lens.

\paragraph{Source and lens detections ($N$-star fits)}
The general $N$-star formalism of Sect.~\ref{sec:nstar_param} extends naturally to multiple science cases: distinguishing a free-floating planet candidate from a planet on a wide orbit around an undetected host \citep{Mroz2024a}, reveal a third star component of the microlensing system, or simply refine the source-lens solution for crowded fields. In the first case, an apparent FFP candidate, identified from a 1-star fit at the epoch of the event, may in fact be bound to a host star that lies far enough from the lens, in projected separation, to remain unresolved or blended with a neighbouring source at that epoch. Applying an $N$-star fit to multiple follow up observational epochs allows us to test this directly, if any neighbouring star's proper motion, measured across epochs, is consistent with that expected for the lens, this provides direct evidence that the candidate FFP is instead a planet in a wide orbit around that star, rather than a valid unbound planet. In the second case, the $N$-star fit could help us confirm the light-curve model of a triple lens candidate. Finally, as previously mentioned, the Galactic bulge fields are extremely crowded and as a result the microlensing targets are rarely isolated in the images. An $N$-star fit could ameliorate the precision and accuracy of our solutions and possibly break any encountered degeneracies.

\section{Fitting Examples and Performance } \label{sec:performance}

Here we present some representative examples of the science cases mentioned above. A more in depth analysis of numerous simulated Euclid Galactic Bulge events using the Q2 PSF models \citep{Q2-TP002} is presented in the companion paper \citep{Rektsini2026}. Similar to that analysis, here we construct a controlled sample of simulated observations with known, injected sources, and demonstrate Ephsta's ability to recover them. 

\subsection{PSF models} \label{sec:sim_generation}

All simulations use an analytic PSF with an elliptical Moffat profile,
\begin{equation}
I(r) \propto \left[1 + \left(\frac{r}{\alpha}\right)^2\right]^{-\beta}
\end{equation}

with $\beta = 3$ and a modest ellipticity $e = 0.08$ at a position angle of $35^\circ$. The scale radius $\alpha$ is set so that the FWHM equals the published Euclid VIS value of $0.18''$ (corresponding to $1.8$ pixels at the VIS pixel scale of $0.1''$\,pix$^{-1}$ \citep{EuclidSkyVIS}). We note that this FWHM is slightly larger than the Euclid Q2 PSF FWHM ( a mean value of $0.14''$ is reported in \cite{Q2-TP002}). The profile is sampled at the native pixel scale on a $41\times41$ pixel stamp and normalised to unit sum. It is not fitted to, or derived from, any Euclid or Roman PSF product, so it does not reproduce their detailed structures (wings, diffraction features, spatial variation). The same PSF is used to generate the simulated images and to fit them, so these tests isolate the performance of the pipeline itself and do not include PSF-model mismatch. As we previously explained, the study of PSF model errors in the fitting is part of the second follow-up paper of the series \citep{Rektsini2026}.

\subsection{Simulated Data}
\begin{figure}
\begin{center}
\includegraphics[width=\columnwidth]{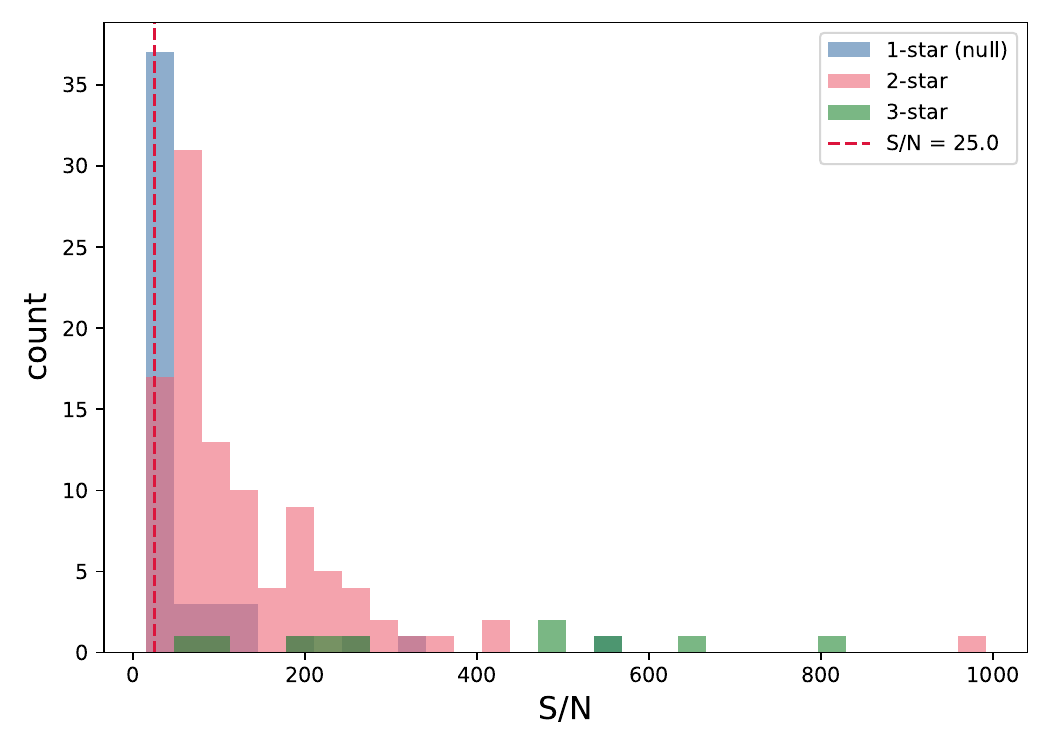}
\caption{S/N distribution of all the events generated for all three sets. }
\label{fig:snr}
\end{center}
\end{figure}

\begin{figure}
\begin{center}
\includegraphics[width=\columnwidth]{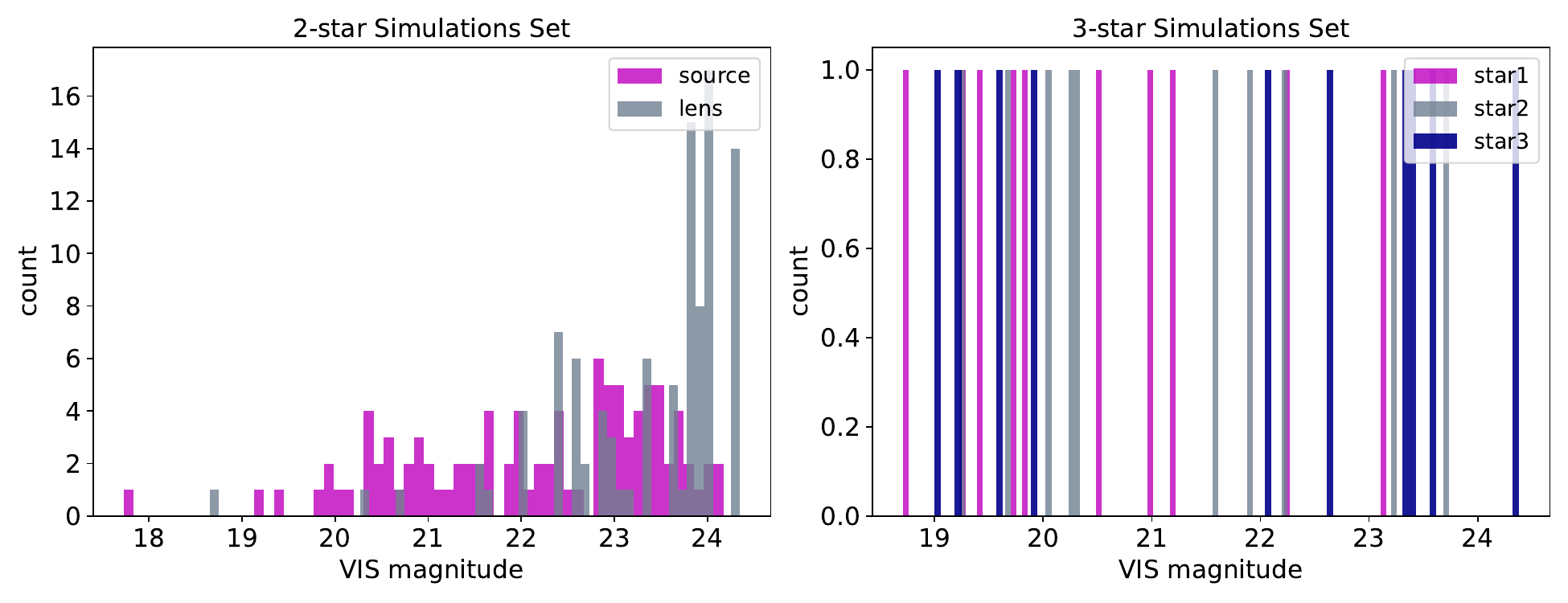}
\caption{Magnitude distribution of each stars generated for 2-stars case (left) and the 3-star case (right). }
\label{fig:mag}
\end{center}
\end{figure}

For each simulated event we create a $13\times13$ pixel cutout ($h_s = 6$) containing point sources placed with sub-pixel accuracy by B-spline interpolation of the PSF, a uniform sky background of 140.23 ADU mean value, and noise following the VIS detector model (gain $3.48\,e^-$\,ADU$^{-1}$, read noise $3.245\,e^-$). We generate three sets:
\begin{itemize}
\item 50 isolated stars (no companion), used to measure the false-positive rate of the 2-star model;
\item 100 two-star events with separations of $0.1$--$3$ pixels, flux ratios in $[0.04,0.49]$ and random orientations;
\item one fixed pair ($S_{12} = 1.4$ pix, $\theta_{12} = 65.7^\circ$, $\xi_{12}$ = $0.26$) combined with a third star at 10 different positions, as an illustrative 3-star example.
\end{itemize}
The signal-to-noise distributions of the three sets are shown in Fig.~\ref{fig:snr} and the magnitude distributions of each star for the 2-star and 3-star science cases are shown in Fig.~\ref{fig:mag}.

\subsection{Fitting procedure}
 Each cutout is fitted by minimising $\chi^2$ within a circular aperture of radius 5 pixels, with pixel variances set by the gain and read noise. The 1-star model ($x, y$, flux, sky) is initialised from the aperture photocenter. The 2-star model uses the grid search followed by the simplex (AMOEBA) and the TRF refinement and the MCMC then samples the posterior around that solution. Fits are compared through $\Delta\chi^2 = \chi^2_{\rm 1\star} - \chi^2_{\rm 2\star}$ (the $\Delta$BIC criterion is also reported).

\section{Results}\label{results}

The results presented here are illustrative examples that demonstrate Ephsta's ability to study and fit a representative set of events. These results are not meant to be used as an assessment of the pipeline's successful fitting rates. 

\subsection{Isolated stars}
\label{sec:null_test}

To calibrate the detection criterion we fitted 50 simulated isolated stars with both the 1-star and the 2-star model. Since the 1-star model is the true model for these images, any preference for the 2-star model is defined as a false positive. The distribution of $\Delta\chi^2 = \chi^2_{1\star} - \chi^2_{2\star}$ has a median of 2.3, a 95th percentile of 8.3 and a 99th percentile of 9.7. Only 2 of the 50 stars (4\%) exceed our adopted threshold $\Delta\chi^2 > 9$, and none reaches $\Delta{\rm BIC} > 0$ (equivalent to $\Delta\chi^2 > 12.7$ for three additional parameters and $N = 69$ pixels) and $\Delta{\rm BIC} > 10$ (Table~\ref{tab:null_fp}). The AIC criterion, which only requires $\Delta\chi^2 > 6$, is too permissive (20\% false positives) and is not used. 
With only 50 stars the uncertainty on each rate is substantial (Table~\ref{tab:null_fp}). Figures ~\ref{fig:corner1good} and~\ref{fig:corner1bad} represent examples of the parameter distributions for an isolated well defined case and a false positive. 

\begin{table}
\centering
\caption{False-positive rates of the model-selection criteria on the
50 isolated stars. All criteria use the MCMC best-fitting $\chi^2$
of the 1-star and 2-star models (sky free in both). For the
information criteria, $\Delta k = 3$ extra parameters and $N = 69$
pixels inside the fit aperture, so that
$\Delta{\rm AIC} = \Delta\chi^2 - 6$ and
$\Delta{\rm BIC} = \Delta\chi^2 - 3\ln N = \Delta\chi^2 - 12.7$.
Intervals are 95\% exact binomial confidence limits.}
\label{tab:null_fp}
\begin{tabular}{lccc}
\hline
Criterion & False positives & Rate (\%) & 95\% interval (\%) \\
\hline
$\Delta\chi^2 > 9$  & 2/50 & 4  & 0.5--13.7 \\
$\Delta{\rm AIC} > 0$ & 10/50 & 20 & 10.0--33.7 \\
$\Delta{\rm BIC} > 0$ & 0/50 & 0  & 0--7.1 \\
$\Delta{\rm BIC} > 10$ & 0/50 & 0  & 0--7.1 \\
\hline
\end{tabular}
\end{table}

\subsection{Two-star fits}
\label{sec:res_2star}

We fit the 100 simulated two-star events (separations $S\in[0.1,3]$~pixel, flux ratios $\xi\in[0.04,0.49]$, median S/N $\simeq85$) with the PSF used for the injection. Since the PSF FWHM is $\simeq1.8$~pixel, the separation range corresponds to $0.06$--$1.7$~FWHM, and 38 events lie below 1~pixel ($0.56$~FWHM). Accuracy is defined as $(\mathrm{true}-\mathrm{model})/\mathrm{true}$ with a 15\% threshold, applied to the posterior median. Precision is the posterior half-width, $\tfrac12(P_{84}-P_{16})/\mathrm{true}$, and is checked at 10\%, 20\% and 65\% for accurate events.

\subsubsection{Companion detection}

Using the criterion $\Delta\chi^2=\chi^2_{1\star}-\chi^2_{2\star}>9$, calibrated on the isolated-star set, the 2-star model is preferred in 85 of 100 events. The detection efficiency is 7/16 (44\%) for $S<0.5$~pixel ($0.28$~FWHM), 16/22 (73\%) for $0.5\le S<1$~pixel, and 100\% (62/62) for $S\ge1$~pixel. For the nine companions missed below $0.5$~pixel, the free sky and flux of a single star absorb the faint wings of the unresolved companion, with $\Delta\chi^2$ between 0 and 7.8 (median 5.4), never above the 95th percentile of the isolated-star distribution (8.3). The same conclusions follow from the $\Delta$BIC criterion (79\% of events with $\Delta\mathrm{BIC}>0$).

\subsubsection{Accuracy and precision}

\begin{figure}
\centering
\includegraphics[width=\columnwidth]{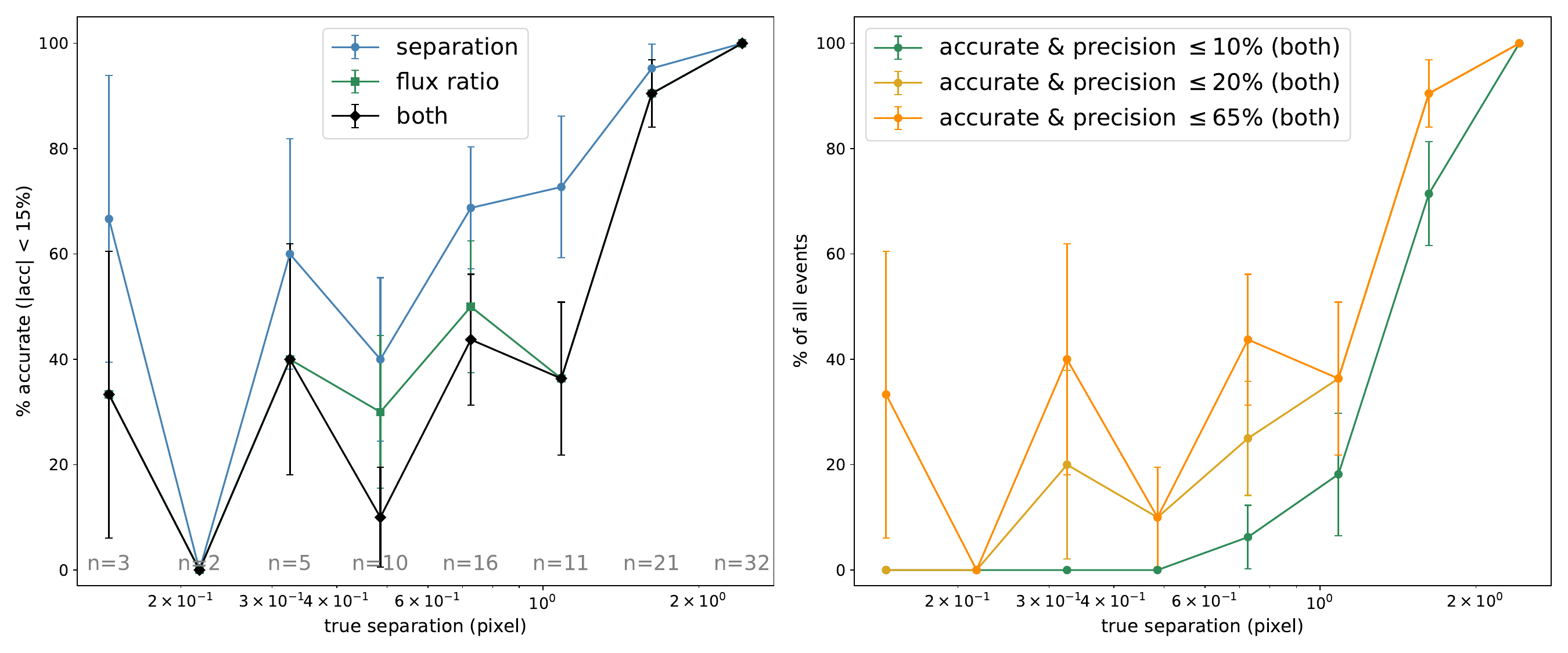}
\caption{Fraction of accurate (and accurate + precise) fits as a function of true separation, with the separation in units of the PSF FWHM on the top axis.}
\label{fig:eff_sep}
\end{figure}

\begin{figure}
\centering
\includegraphics[width=\columnwidth]{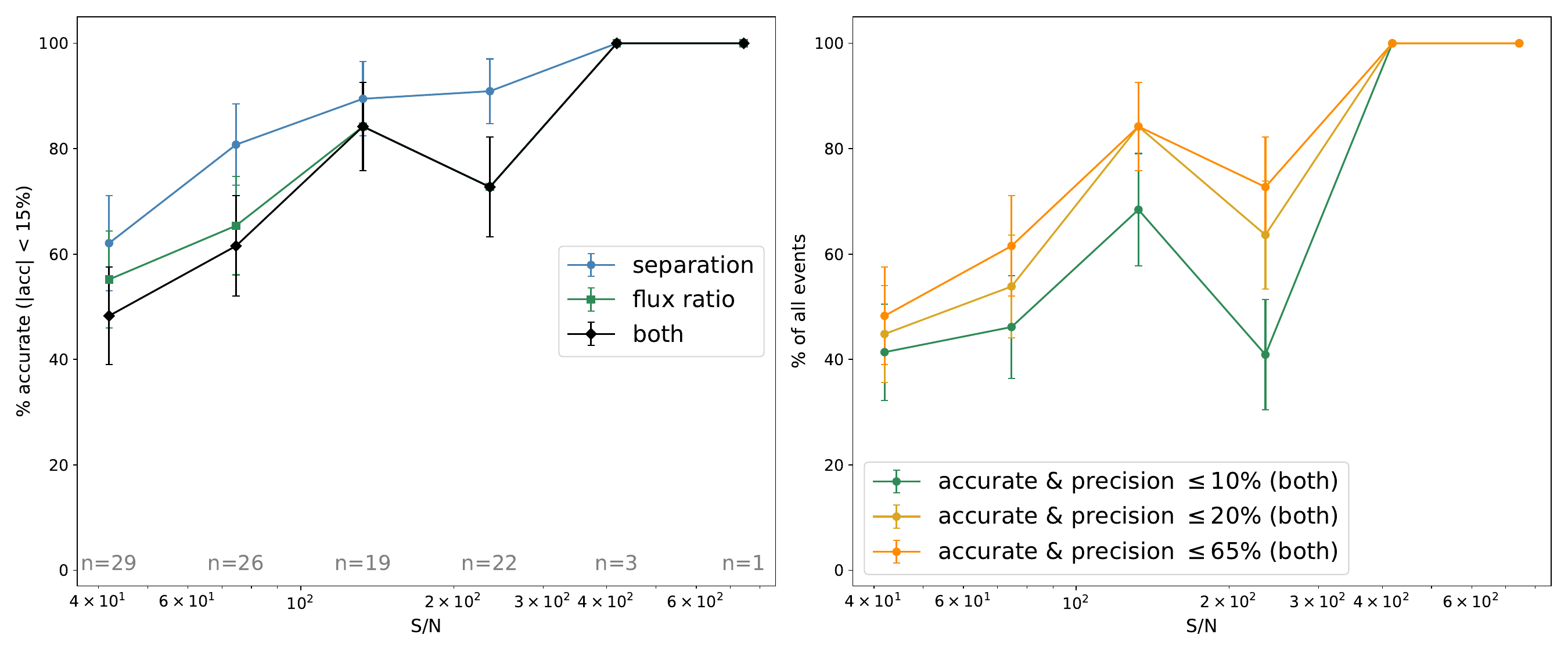}
\caption{Fraction of accurate (and accurate + precise) fits as a function of the S/N.}
\label{fig:eff_snr}
\end{figure}

\begin{figure}
\centering
\includegraphics[width=\columnwidth]{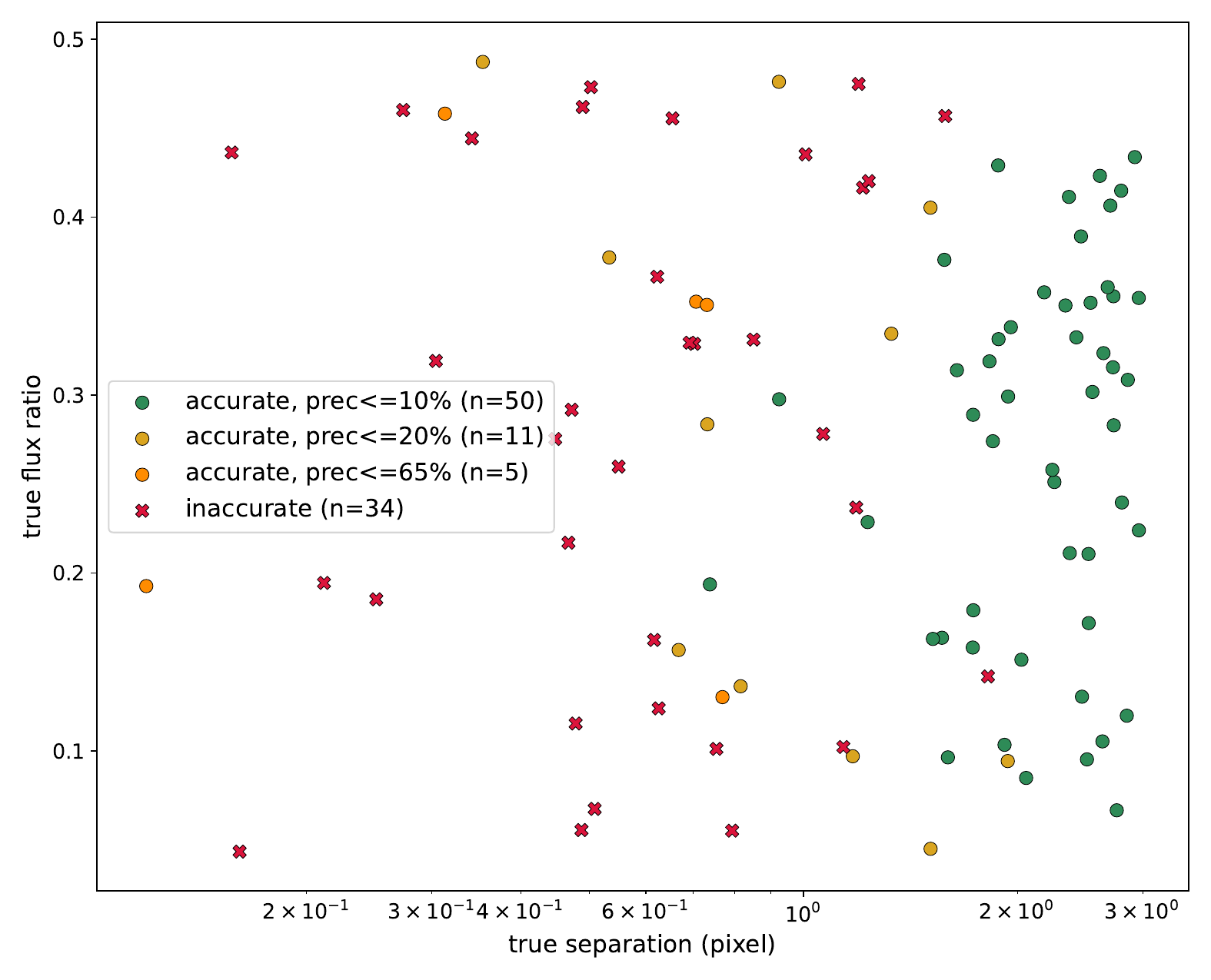}
\caption{Map of the accuracy and precision of the fits as a function of their true source-lens flux ratio and separation.}
\label{fig:outcome}
\end{figure}

Table~\ref{tab:acc} summarises the results. Over the whole sample the separation is accurate in 80\% of events, the flux ratio in 69\%, and both simultaneously in 66\%; 50\% of all events are jointly accurate and precise to 10\%. The success rate depends strongly on separation (Figs.~\ref{fig:eff_sep} and~\ref{fig:outcome}): below $\simeq0.9$~pixel the joint success rate varies between 0 and 44\% from bin to bin (2--16 events per bin), it is 36\% between 0.9 and 1.3~pixel, rises to 90\% between 1.3 and 2~pixel, and reaches 100\% between 2 and 3~pixel. Only three events below 0.5~pixel are accurate ($S=0.12$, 0.31 and 0.35~pixel, with S/N between 62 and 237). For $S\ge1$~pixel, 93.5\% of separations, 85.5\% of flux ratios and 85.5\% of events jointly are accurate, and 77.4\% are also precise to 10\% (85.5\% to 20\%). For $S<1$~pixel only 57.9\% (separation), 42.1\% (flux ratio) and 34.2\% (joint) are accurate, and these events are the ones close to the detection limit discussed above. The overall rate therefore reflects the uniform sampling of $S$, 38\% of which lies below 1~pixel. The efficiency is mainly set by $S$, but also depends on S/N (Fig.~\ref{fig:eff_snr}): the joint success rate is 54\% for S/N$<85$ and 78\% above. Splitting at 1~pixel, the S/N dependence is weak for $S\ge1$~pixel (80\% and 91\% below and above S/N$=85$), but strong for $S<1$~pixel (15\% and 56\%). Figures~\ref{fig:corner2good} and~\ref{fig:corner2deg} show the parameter distributions for the 2-star best-fit solution with Ephsta for a well retrieved event with $S>1$ pixel and a degenerate case with $S<<1$.

The nine events with $S\ge1$~pixel that fail the joint criterion fall in two groups. Five ($S=1.0$--$1.6$~pixel) are near-equal pairs ($\xi=0.42$--$0.47$) at low S/N (32--51): the flux ratio is underestimated by 21--71\% and, in four of them, the separation is overestimated by 8--32\%, i.e. the flux is assigned unevenly between the two stars. The other four are marginal, with flux-ratio errors of 18--22\% and separation errors of at most 15\%, for faint companions ($\xi=0.10$--$0.14$) or separations of $1.07$--$1.19$~pixel. In seven of the nine events the MCMC solution agrees with the AMOEBA one. In event 31 AMOEBA converged to a worse solution ($\chi^2=308$, against 137 for the MCMC), and in event 29 the MCMC flux ratio (0.28) differs from the AMOEBA one (0.48).

\paragraph{Overconfident solutions.} 
Among the 20 events with an inaccurate separation, 3 have a precision better than 10\% and 9 better than 20\%; for the flux ratio the numbers are 4 of 31 and 11 of 31. The posterior width therefore does not always reflect the true error, in particular in degenerate cases where the chain explores a single mode.

\begin{table}
\centering
\small
\setlength{\tabcolsep}{4pt}
\caption{Fraction of the 100 two-star events with accuracy $<15\%$, and with additional precision thresholds. Values in parentheses are for events with $S\ge1$~px (62 events).}
\label{tab:acc}
\begin{tabular}{lccc}
\hline\hline
 & Separation & Flux ratio & Both \\
\hline
Accurate ($<15\%$) & 80\% (93.5\%) & 69\% (85.5\%) & 66\% (85.5\%) \\
+ precision $<10\%$ & 67\% & 51\% & 50\% (77.4\%) \\
+ precision $<20\%$ & 74\% & 63\% & 61\% (85.5\%) \\
+ precision $<65\%$ & 80\% & 69\% & 66\% \\
\hline
\end{tabular}
\end{table}

\subsubsection{Degeneracy}

\begin{figure*}
\centering
\includegraphics[width=\textwidth]{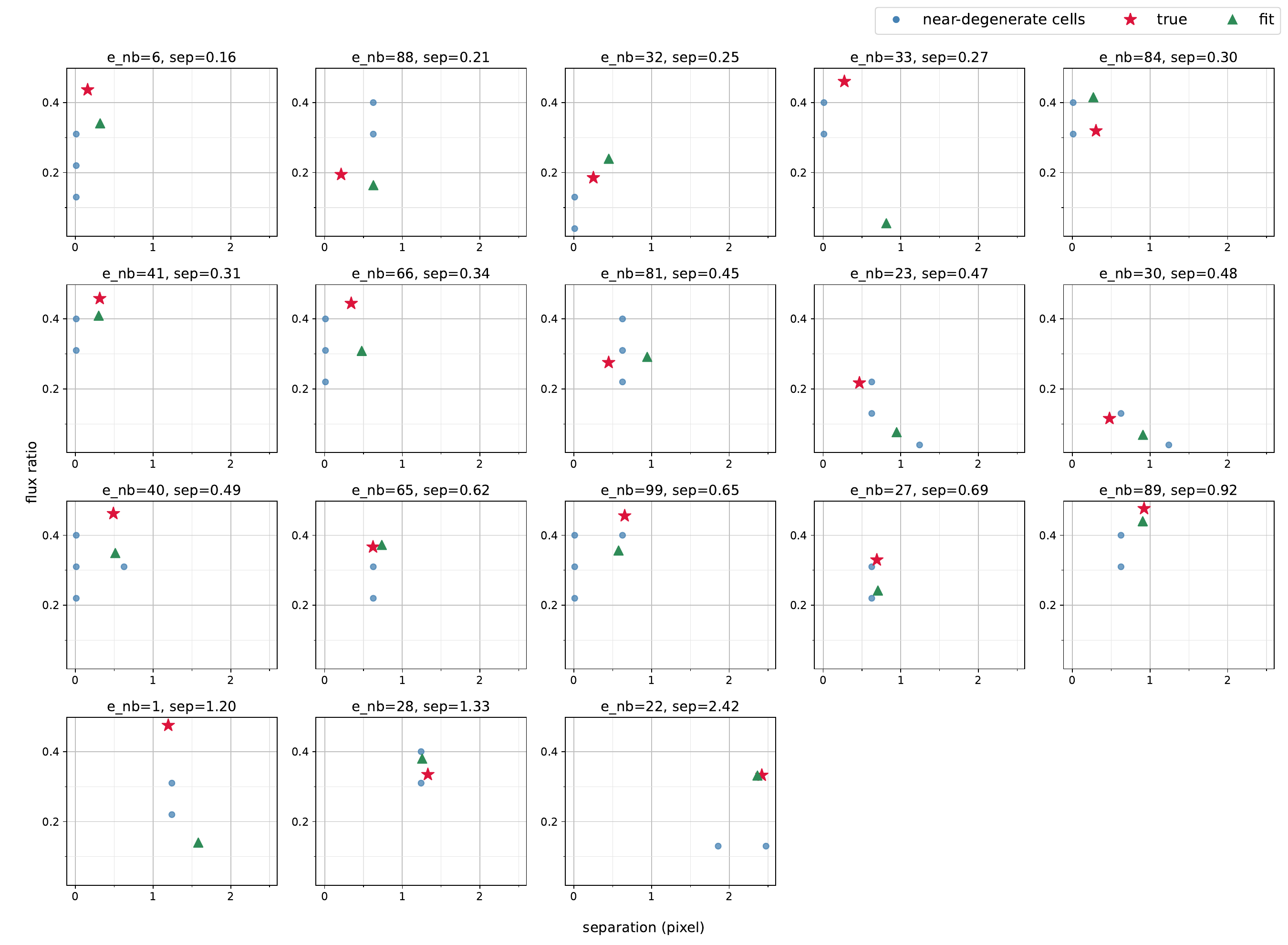}
\caption{$\chi^2$ maps of the 18 degenerate events, with the true and fitted solutions marked.}
\label{fig:degen}
\end{figure*}

We inspected the $\chi^2$ maps of the grid search for near-degenerate solutions, defined as more than one $(\xi,S)$ cell within $\Delta\chi^2<1$ of the minimum. Of the 100 events, 18 are degenerate, and none of these has two or more disconnected solutions. In 11 of the 100 events the minimum of the map lies at the lower boundary of the separation grid. Degeneracy is closely tied to failure: 41\% of the inaccurate events are degenerate (14 of 34), against 6\% of the accurate ones (4 of 66), and the median separation error is 25\% for degenerate events and 2.4\% for the others. Fifteen of the 18 degenerate events have $S=0.16$--$0.92$~px. Of the three at larger separations, two are fitted correctly ($1.33$ and $2.42$~pixel), so the degeneracy is benign there, but the third (event 1, $1.20$~pixel) is a near-equal pair ($\xi=0.47$) and is fitted inaccurately. The per-event $\chi^2$ maps are shown in Fig.~\ref{fig:degen}. The EGBS simulations \citep{Rektsini2026} also show that the degeneracy is a resolution effect and only the $\xi S^2$ combination can be potentially constrained when the pair is not resolved, since this usually leaves a nearly flat valley in the $(S,\xi)$ plane.

\begin{figure*}
\centering
\includegraphics[width=\textwidth]{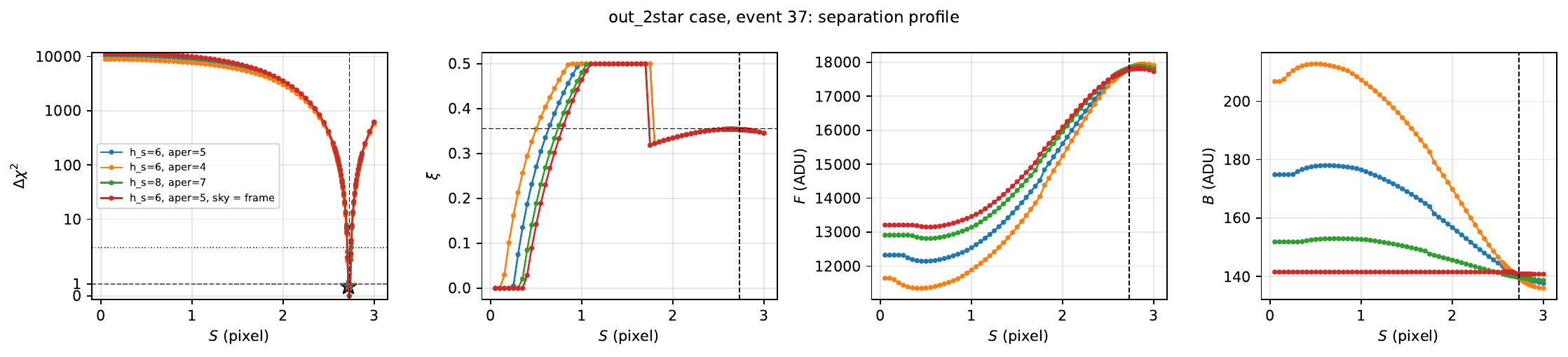}\\[2mm]
\includegraphics[width=\textwidth]{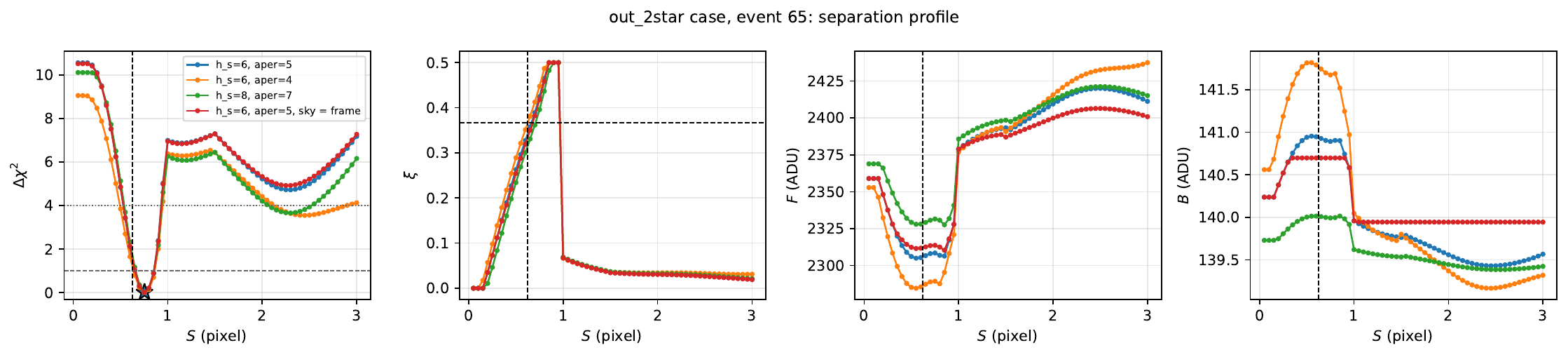}
\caption{Separation profiles of the simulated two-star events 37 (top, $S=2.73$~pixel, $\xi=0.36$, resolved; note the logarithmic scale of the first panel) and 65 (bottom, $S=0.62$~pixel, $\xi=0.37$, degenerate). From left to right: the scaled profile $\Delta\chi^2_\mathrm{p}$ (Eq.~\ref{eq:dprofile}), and the flux ratio $\xi$, total flux $F$ and sky $B$ refitted at each separation. Each colour corresponds to one $(h_s, R_\mathrm{ap})$ setting; the red curve uses $h_s=6$, $R_\mathrm{ap}=5$ with the sky fixed to its value measured in the frame. The star marks the AMOEBA solution, the dashed vertical lines the injected separation and the dashed horizontal line in the second panel the injected flux ratio; the dashed and dotted horizontal lines in the first panel mark $\Delta\chi^2_\mathrm{p}=1$ and 4.}
\label{fig:profiles}
\end{figure*}

Figure~\ref{fig:profiles} shows the separation profiles, described in Sect.~\ref{sec:profile}, of two events. Event 37 ($S=2.73$~pixel, $\xi=0.36$, S/N$\,=218$) is resolved: its profile has a single minimum at the injected separation, so narrow that $\Delta\chi^2_\mathrm{p}$ exceeds 4 about 0.02~pixel from it and 1000 below 2.2~pixel, while $\xi$, $F$ and $B$ are constant around it and identical for all the settings. The MCMC gives $S=2.73\,[2.72, 2.74]$~pixel and $\xi=0.354\,[0.351, 0.357]$ (median and 16--84\% range), and fixing $S$, $\xi$ and $\theta$ to the injected values raises the best $\chi^2$ by only 0.4. This means that the separation is successfully set by the data.

\begin{figure*}
\centering
\includegraphics[width=\textwidth]{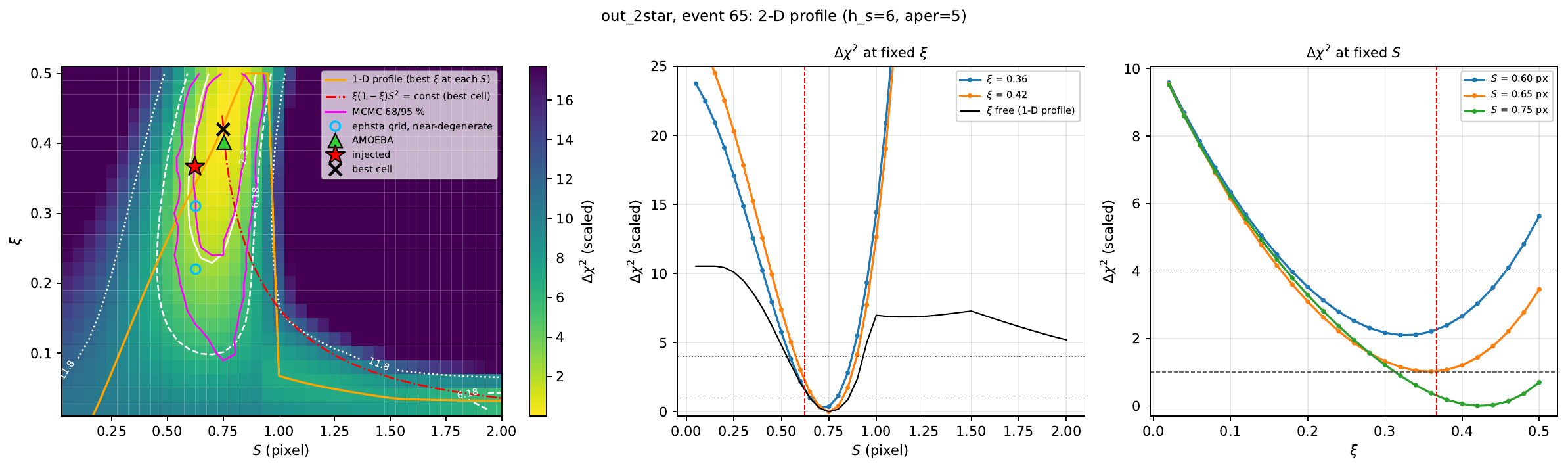}
\caption{Two-dimensional profile of event 65 ($h_s=6$, $R_\mathrm{ap}=5$). Left: $\Delta\chi^2_\mathrm{p}(S,\xi)$, where at each $(S,\xi)$ the photocentre, total flux, position angle and sky are refitted, with the contours $\Delta\chi^2_\mathrm{p}=2.3$, 6.18 and 11.8 (68.3, 95.4 and 99.7\% for two parameters). The orange line follows the one-dimensional profile of Fig.~\ref{fig:profiles}, the red dash-dotted line the curve of constant elongation $\xi(1-\xi)S^2$ through the best cell, and the magenta contours enclose 68 and 95\% of the MCMC samples. The red star marks the injected solution, the triangle the AMOEBA fit, the cross the best cell and the open circles the near-degenerate cells of the grid search (Fig.~\ref{fig:degen}). Middle: $\Delta\chi^2_\mathrm{p}$ against $S$ at fixed $\xi$, with the one-dimensional profile ($\xi$ free) in black. Right: $\Delta\chi^2_\mathrm{p}$ against $\xi$ at fixed $S$. The dashed vertical lines mark the injected values.}
\label{fig:profmap}
\end{figure*}

Event 65 is one of the degenerate events of Fig.~\ref{fig:degen} ($S=0.62$~pixel, $\xi=0.37$, S/N$\,=60$); Fig.~\ref{fig:profmap} also shows its two-dimensional profile $\Delta\chi^2_\mathrm{p}(S,\xi)$. The AMOEBA fit ($S=0.75$~pixel, $\xi=0.40$, $\chi^2=69.1$ for 62 degrees of freedom) and the MCMC ($S=0.74\,[0.65, 0.81]$~pixel, $\xi=0.37\,[0.25, 0.46]$) both overestimate the separation by about 20\%, while recovering the flux ratio. The profile has a single minimum at the AMOEBA separation, with $\Delta\chi^2_\mathrm{p}<1$ over $0.65$--$0.85$~pixel, and the injected separation lies at the edge of this interval. Fixing $S$, $\xi$ and $\theta$ to their injected values and refitting the photocentre, flux and sky raises $\chi^2$ by only 2.05, less than the value of about 3 expected from the noise alone for three fixed parameters. The data of this event favour a more elongated image than injected, with $\xi(1-\xi)S^2=0.137$~pixel$^2$ instead of $0.090$~pixel$^2$, so the separation error is a $1\sigma$ fluctuation of the noise, not an actual failure of the optimiser. The profiles computed with a smaller aperture ($R_\mathrm{ap}=4$), with a larger cutout and aperture ($h_s=8$, $R_\mathrm{ap}=7$) and with the sky fixed to its value measured in the frame coincide below 1~pixel, so neither the aperture nor the sky is involved. Above 1~pixel all four profiles show a second, shallow minimum at $S\simeq2.3$~pixel ($\Delta\chi^2_\mathrm{p}\simeq3.6$--4.7) in which a very faint companion ($\xi\simeq0.03$) absorbs a noise fluctuation. Even though this is not the purpose of this test, this case shows how a profile can reveal alternative solutions that could be missed by only a single fit.

The flux ratio is much less constrained than the separation. At a fixed separation of $0.75$~pixel any ratio between $0.33$ and $0.50$ is within $\Delta\chi^2_\mathrm{p}<1$ of the best fit (Fig.~\ref{fig:profmap}, right), and the 68\% region of the two-dimensional profile extends over $\xi\simeq0.22$--$0.48$ but only $S\simeq0.68$--$0.80$~pixel. When the pair is not resolved the image constrains mainly its elongation, i.e.\ the second moment of the light distribution along the pair axis, which is proportional to $\xi(1-\xi)S^2$. For $\xi\ll0.5$ this reduces to $\xi S^2$ and leaves the valley along $S$ seen in faint-companion events, but near $\xi=0.5$ the factor $\xi(1-\xi)$ changes by only about 12\% between $\xi=0.33$ and $0.5$, so for a near-equal pair the elongation fixes $S$ and leaves $\xi$ almost free. The fitted flux ratio of event 65 is close to the injected one only because both lie in this flat range. This also explains its $\chi^2$ map in Fig.~\ref{fig:degen}: the grid samples the separation only at 0.63 and 1.24~pixel around the valley, and in the 0.63~pixel column the flat direction in $\xi$ appears as several near-degenerate cells, all inside the 95\% region of the profile. Above $S\simeq0.9$~pixel ($\simeq0.5$~FWHM) the pair starts to be resolved, the profile no longer follows the curve of constant elongation and $\Delta\chi^2_\mathrm{p}$ rises steeply. The injected solution lies at the boundary of the 68\% region of the two-dimensional profile ($\Delta\chi^2_\mathrm{p}=2.2$ in the nearest cell), and the MCMC samples (Fig.~\ref{fig:profmap}, magenta contours) fill the same region as the profile.

\subsection{Three-star fits}
\label{sec:res_3star}

As an illustration of the three-star model we simulated 10 systems in which a third star is added to a fixed source--lens pair ($S_{12}=1.4$~pixel, $\xi_{2}=0.26$, $\theta_{12}=65.7^\circ$). The third star has a random separation $S_{13}=1.3$--$5.0$~pixel, flux fraction $\xi_{3}=0.05$--$0.41$, random position angle, and the total S/N ranges from 74 to 812. Here $\xi_i$ is the flux of star~$i$ divided by the total flux of the three stars. Each event is fitted with the two-star and the three-star model, using the same PSF and noise model as in the two-star tests (13$\times$13 pixel cutouts, 69 pixels in the aperture, sky left free). The three-star MCMC has 10 free parameters (three more than the two-star one) and uses 40 walkers and 8000 steps (1500 discarded).
The AMOEBA three-star solution was not always a reliable starting point (third star at the edge of the separation range, or flux fractions exchanged between stars or at the prior limit), so for all events we also started the MCMC from a least-squares solution built one star at a time: a star is added at each peak of the residual image of the previous fit, the three flux fractions are permuted among the three positions, and the solution with the lowest $\chi^2$, including the refined AMOEBA solution, is kept.
The injected star labels are arbitrary, so before computing accuracies each fitted star is matched to the injected star that minimises the position and flux-fraction difference. 

\paragraph{Model preference.} 
The three-star model is preferred in all 10 events (Table~\ref{tab:3star}). The two-star fits leave $\chi^2=119$--$1.9\times10^4$, while the three-star fits reach $\chi^2=45$--$80$ for an expected value of about 59 (69 pixels minus 10 parameters). The improvement is $\Delta\chi^2=69$--$1.9\times10^4$ (median $2.7\times10^3$), i.e. $\Delta\mathrm{BIC}\ge56$ after the penalty of $3\ln69=12.7$ for the three additional parameters. The smallest improvement is for the faintest third star (event~3, $\xi_3=0.05$, S/N$=252$).
The highest $\chi^2$ (79.5, event~5, S/N$=215$) has a probability of 4\% for 59 degrees of freedom, as expected for the largest of 10 fits, and it is not found for the brightest events, so it does not indicate a PSF mismatch.

\paragraph{Accuracy and precision.} 
The separations of both companions are accurate to 15\% in all 10 events, and the flux fractions in 9 and 8 events for $\xi_2$ and $\xi_3$ respectively. Eight of the 10 events are accurate in all four parameters; seven of these are also precise to within 10\% in every parameter, and all eight to within 20\%. The two failures are the most compact and the faintest configurations. In event~1 (S/N$=74$) the third star lies only 1.3~pixel from star~1, on the opposite side from star~2, so the three stars lie within about 2~pixel of each other. The positions are recovered ($S_2$ and $S_3$ to 1\% and 12\%) and the fit is as good as expected ($\chi^2=57.4$), but the flux is shared differently among the three stars: $\xi_2=0.42$ instead of 0.26 and $\xi_3=0.35$ instead of 0.30. The posterior width of $\xi_2$ (12\%) is much smaller than this error, so, as for the near-equal pairs of the two-star tests, the chain explores only one of the possible flux assignments. In event~3 the third star is the faintest of the sample ($\xi_3=0.05$): its separation is accurate to 9\%, but its flux fraction is overestimated ($\xi_3=0.09$), with a posterior width of 81\% that reflects this uncertainty. As in the two-star tests, the flux of a faint companion and the flux sharing in an unresolved configuration are the least well constrained quantities.

\begin{table*}
\centering
\caption{Three-star fits: injected and recovered separations and flux fractions (posterior medians), accuracy $(\mathrm{true}-\mathrm{model})/\mathrm{true}$, and $\chi^2$ of the two- and three-star fits. Stars are matched to the injected ones (see text); events marked with $^\dagger$ have swapped labels.}
\label{tab:3star}
\begin{tabular}{rrcccccccccc}
\hline\hline
Event & S/N & $S_2$ (px) & acc. (\%) & $\xi_2$ & acc. (\%) & $S_3$ (px) & acc. (\%) & $\xi_3$ & acc. (\%) & $\chi^2_{3\star}$ & $\chi^2_{2\star}$ \\
\hline
0$^\dagger$ & 492 & 1.39 & 0.6 & 0.26 & $-0.5$ & 4.70 & 0.0 & 0.36 & 0.0 & 55.5 & 15420 \\
1$^\dagger$ & 74 & 1.39 & 0.9 & 0.42 & $-60.3$ & 1.45 & $-12.4$ & 0.35 & $-19.3$ & 57.4 & 138 \\
2 & 182 & 1.37 & 2.4 & 0.27 & $-4.5$ & 2.36 & 1.3 & 0.09 & 0.0 & 49.1 & 707 \\
3 & 252 & 1.31 & 6.5 & 0.24 & 9.4 & 2.19 & 9.3 & 0.09 & $-69.2$ & 50.1 & 119 \\
4$^\dagger$ & 653 & 1.40 & $-0.1$ & 0.26 & $-0.2$ & 3.40 & 0.1 & 0.41 & $-0.1$ & 45.2 & 10524 \\
5 & 215 & 1.40 & 0.3 & 0.27 & $-4.3$ & 2.97 & $-0.6$ & 0.13 & $-0.3$ & 79.5 & 688 \\
6 & 102 & 1.40 & 0.2 & 0.25 & 3.0 & 4.77 & $-2.5$ & 0.09 & $-3.6$ & 77.9 & 259 \\
7$^\dagger$ & 554 & 1.40 & 0.0 & 0.26 & 0.6 & 3.75 & $-0.1$ & 0.39 & 0.0 & 47.3 & 8499 \\
8 & 483 & 1.41 & $-0.6$ & 0.25 & 2.3 & 4.11 & $-0.2$ & 0.05 & 0.4 & 58.6 & 4884 \\
9$^\dagger$ & 812 & 1.40 & 0.0 & 0.26 & 0.0 & 5.04 & 0.2 & 0.32 & 0.1 & 50.7 & 19426 \\
\hline
\end{tabular}
\end{table*}

Figure~\ref{fig:corner234} compares the posteriors of the two- and three-star fits for the 3-star system event 4/10. The two-star model, which has to absorb the third star, fails to resolve the two blended stars, swaps the second star with the third star and returns a solution with a much larger $\chi^2$, while the three-star model recovers all three stars and their injected values. Figure~\ref{fig:corner34} shows the posterior distribution of the full 3-star best-fit solution. We note that the test presented here contains only 10 events and a single source--lens configuration, so it is meant as a demonstration that the pipeline can recover three stars, not as a measurement of efficiency rates.

\section{Conclusions}
\label{sec:conclusions}

We have presented Ephsta, a pipeline that fits the positions and fluxes of one, two or $N$ blended point sources in small cutout frames, and we have tested it on simulated events that use an analytic PSF model with a FWHM of 1.8 pixels and a Euclid VIS-like noise model. The pipeline combines a grid search, an AMOEBA optimisation and a TRF cross-check. It then applies an MCMC sampling of the posterior, with the companion positions sampled in Cartesian offsets to avoid the coordinate singularity of the polar parametrisation and finally, it computes separation profiles to reveal degenerate solutions as well as the limits of the information we can derive from an image. The last part is a cross-check that, to our knowledge, has not been used before for sub-pixel PSF fitting of microlensing events. Since our simulations do not use any real PSF model, here we only measure the performance of the method itself, without PSF mismatch. We note that the tests presented here are illustrative and contain several limitations. The same PSF models are used to simulate and to fit the images, the frames contain a single band and the samples are small (50 isolated stars, 100 two-star events and 10 three-star events), so the quoted rates have uncertainties of several per-cent while the three-star test uses only a single source-lens configuration.

First we tested whether Ephsta can reliably distinguish point-source events from blended source-lens images. A threshold of $\Delta\chi^2>9$ between the one- and two-star MCMC fits gives a false-positive rate of 4\% (2/50; 95\% interval 0.5--13.7\%) on isolated stars. The $\Delta\mathrm{BIC}>0$ criterion gives no false positive (0/50; 95\% interval 0--7.1\%). A criterion based only on $\Delta\mathrm{AIC}>0$ is too permissive (20\%). The threshold has to be calibrated on isolated stars simulated with the same PSF and noise as the data. Furthermore, the companion of a two-star event is detected in 7 of the 16 events below 0.5 pixel ($0.28$ FWHM), in 73\% of the events between 0.5 and 1 pixel, and in all events above 1 pixel ($0.56$ FWHM). When the companion is missed, a single star with free flux and sky absorbs the faint wings of the unresolved companion.

Over the whole sample, 66\% of the events have both the separation and the flux ratio accurate to 15\%, and 50\% are also precise to 10\%. The success rate follows the detection transition: 85\% above 1 pixel, but 34\% below. Above 1 pixel, most failures are near-equal pairs at low S/N, for which the flux is shared unevenly between the two stars (flux-ratio errors of 21--71\%); the others are marginal (errors of 18--22\%). Posterior widths underestimate the true errors in some events, so a precision threshold alone does not guarantee an accurate solution. This behaviour is mainly found on events with near-degenerate $\chi^2$ solutions. More precisely, near-degenerate $\chi^2$ solutions are found in 18\% of the events, 15 of the 18 at separations below 0.92 pixel, and are closely linked to inaccurate solutions. They reflect the limited resolution of the PSF: when the pair is not resolved, the data constrain mainly its elongation, $\propto\xi(1-\xi)S^2$, which leaves the separation poorly constrained for faint companions and the flux ratio for near-equal pairs.
Additional information, such as multi-band observations, may break this degeneracy. These results also point out the importance of multi-epoch observations as tracking the evolution of the source-lens separation through time can help break the degeneracies and improve the accuracy of the fits. In this scope, the precursor Euclid Galactic Bulge observations of the Roman fields will be quite valuable in deriving the planetary masses of many Roman upcoming detections and play a role in the fulfilment of the survey's requirements \citep{terry_roman}.

Finally, we present an illustrative test with 10 three-star systems. We found that the three-star model is strongly preferred over the two-star model ($\Delta\mathrm{BIC}\ge56$), recovers both separations within 15\% in all 10 events, and all separations and flux fractions within 15\% in 8 of the 10 events. Each fitted star has to be matched to the injected ones, as the star labels can be exchanged.

Expressed in units of the PSF FWHM, the companion is always detected above about $0.55$ FWHM (1 pixel), whereas below about $0.3$ FWHM (0.5 pixel) the detection is possible but not guaranteed: it depends on the S/N and on the flux ratio (median S/N of 104 for the seven detected companions, against 55 for the nine missed ones), so there is no sharp detection limit. Since the resolving power is set by the width of the PSF rather than by the pixel size alone, the results are expected to scale with the FWHM and the S/N when applied to other instruments, although undersampled data such as Euclid VIS also depend on the sampling.

The results shown here are deduced from a single dither analysis. Both Euclid and Roman provide several dithered exposures of each event. Future work will include the possibility to conduct a joint analysis of multiple dithers of an event (the method is already integrated in the pipeline but has not yet been validated). Combining the dithers is expected to improve the precision of the fits and to reveal the dithers in which the fit has converged to a different local solution. We will also add the possibility to fit an event jointly with observations from several telescopes, and to use constraints from other epochs (e.g. Roman or HST) to reduce false positives and degenerate solutions. Furthermore, the pipeline will have an additional routine to generate an empirical chromatic PSF model using the colour-based isolated stars list per field that will be available with the third companion publication \citep{Natalia2026}.

\begin{acknowledgements}
We would like to thank Christophe Alard for sharing his two point-source fitting method with us. This method represents the core of the Ephsta pipeline. We also thank Valerio Bozza and Clément Ranc for revising the manuscript and providing important feedback. This work was supported by the SPACE-MLENS ANR grant ANR-24-CE31-3263 and the Acad\'emie Spatiale d'Ile de France. 
We acknowledge financial support from the Centre national d’études spatiales (CNES), France (ROR: \url{https://ror.org/04h1h0y33}) within the framework of the \Euclid and Roman missions.
This work was made possible by utilising the CANDIDE cluster at the Institut d’Astrophysique de Paris. The cluster was funded through
grants from the PNCG, CNES, DIM-ACAV, the Euclid Consortium, and the Danish
National Research Foundation Cosmic Dawn Center (DNRF140). It is maintained
by Stephane Rouberol. 
\end{acknowledgements}

\section*{Data availability}
Ephsta is available at \url{https://github.com/not0lia/Ephsta-for-Euclid} along with the version used in this paper together with the
simulation scripts and the injection records of the simulated events.

\section*{Software}
This work made use of NumPy \citep{harris2020}, SciPy \citep{virtanen2020}, Astropy
\citep{astropy2013, astropy2018, astropy2022}, emcee \citep{foreman-mackey2013},
corner \citep{foreman-mackey2016}, pandas \citep{mckinney2010} and Matplotlib \citep{hunter2007}.

%
%

\bibliography{Euclid, DR1, Q2, biblio} 
%
%

%

\begin{appendix}
  \onecolumn 
  
\section{Corner plots}
Examples of corner plots produced by the Ephsta source-lens fits.

\begin{figure}[H]
\centering
\includegraphics[width=\textwidth,height=0.42\textheight,keepaspectratio]{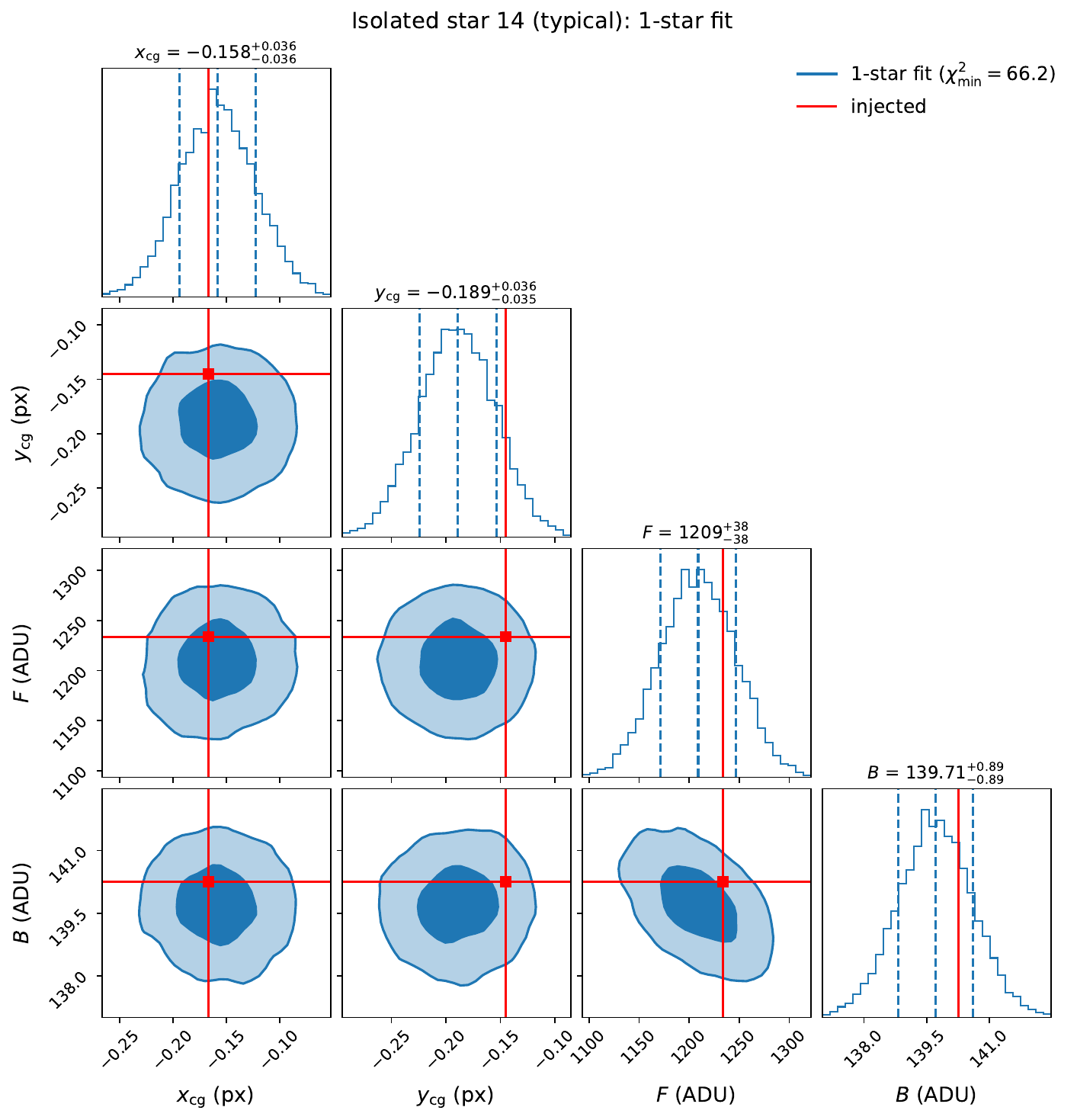}
\caption{Posterior distributions of the 1-star best-fit model for the isolated star (event 14/50). }
\label{fig:corner1good}
\end{figure}

\begin{figure}[H]
\centering
\includegraphics[width=\textwidth,height=0.42\textheight,keepaspectratio]{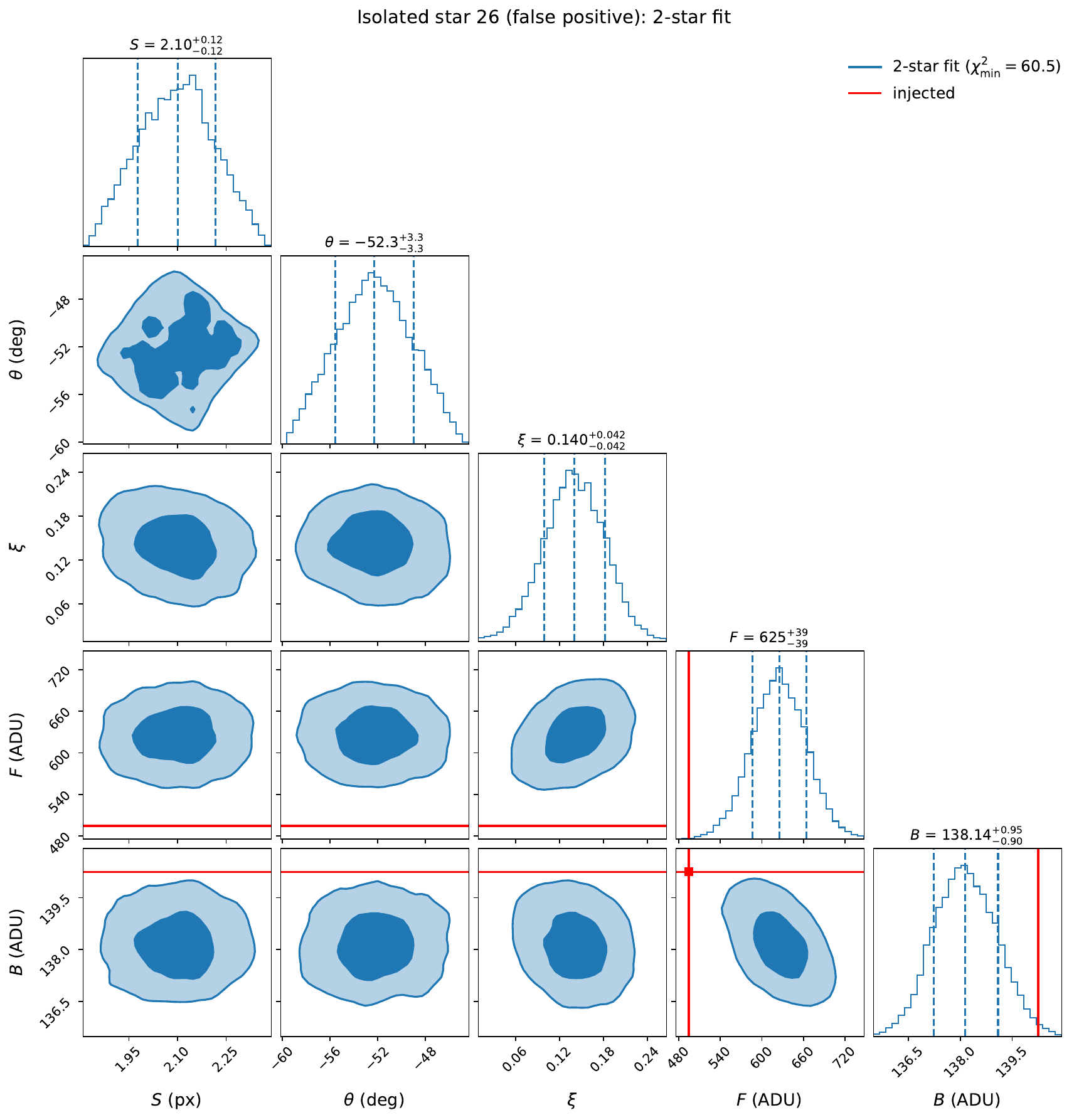}
\caption{Posterior distributions of the 2-star best-fit model for the isolated star (event 26/50). This case represents a false-positive since the algorithm tends to prefer the 2-star fit for this isolated star.}
\label{fig:corner1bad}
\end{figure}

\begin{figure}[H]
\centering
\includegraphics[width=\textwidth,height=0.42\textheight,keepaspectratio]{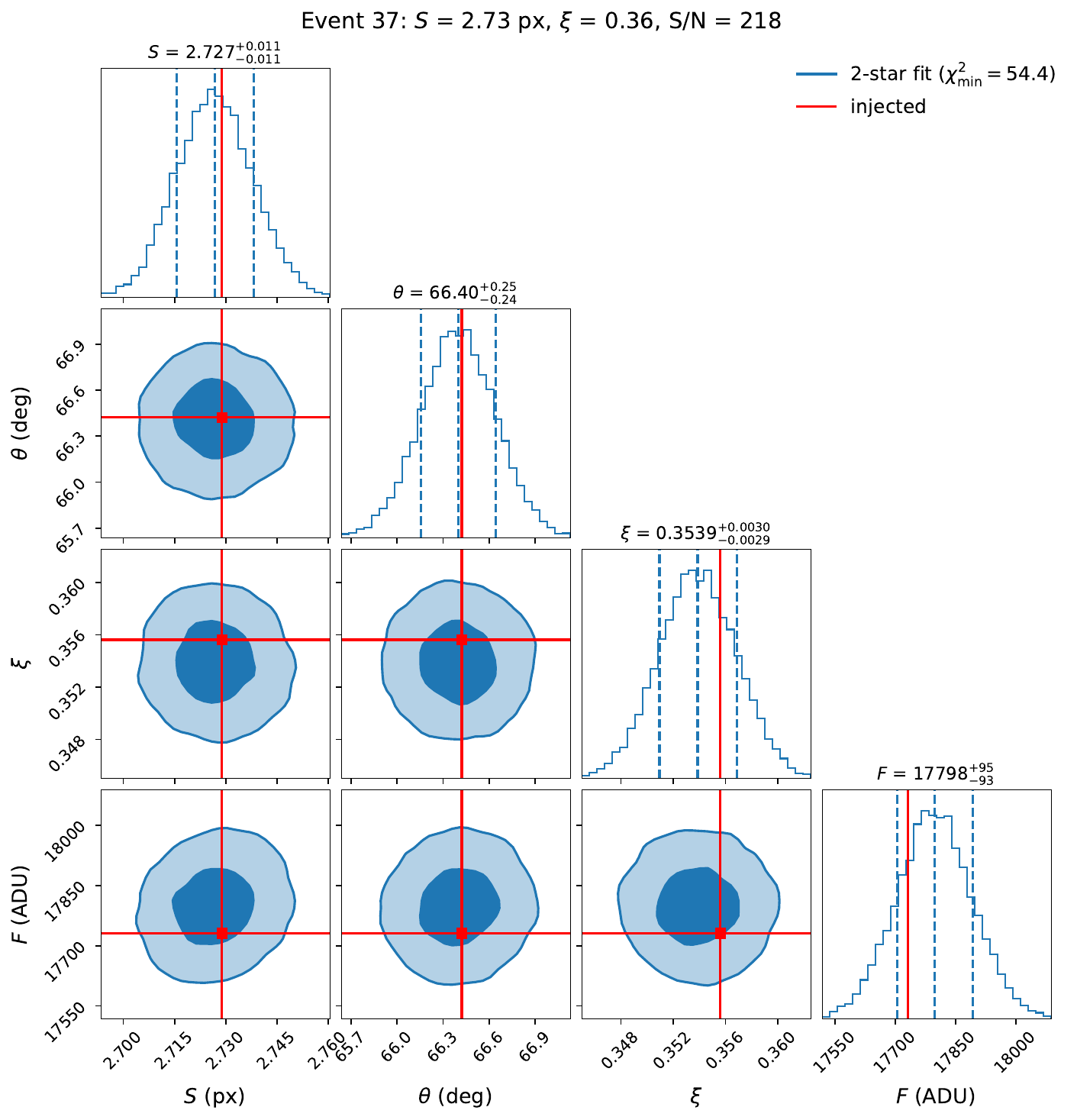}
\caption{Posterior distributions of the 2-star best-fit model for the 2-stars system (event 37/100) with true separation 2.73 pixel and total flux ratio 0.356. We can see how for this event the best-fit solution is both accurate and $ 1\sigma$ precise. }
\label{fig:corner2good}
\end{figure}

\begin{figure}[H]
\centering
\includegraphics[width=\textwidth,height=0.42\textheight,keepaspectratio]{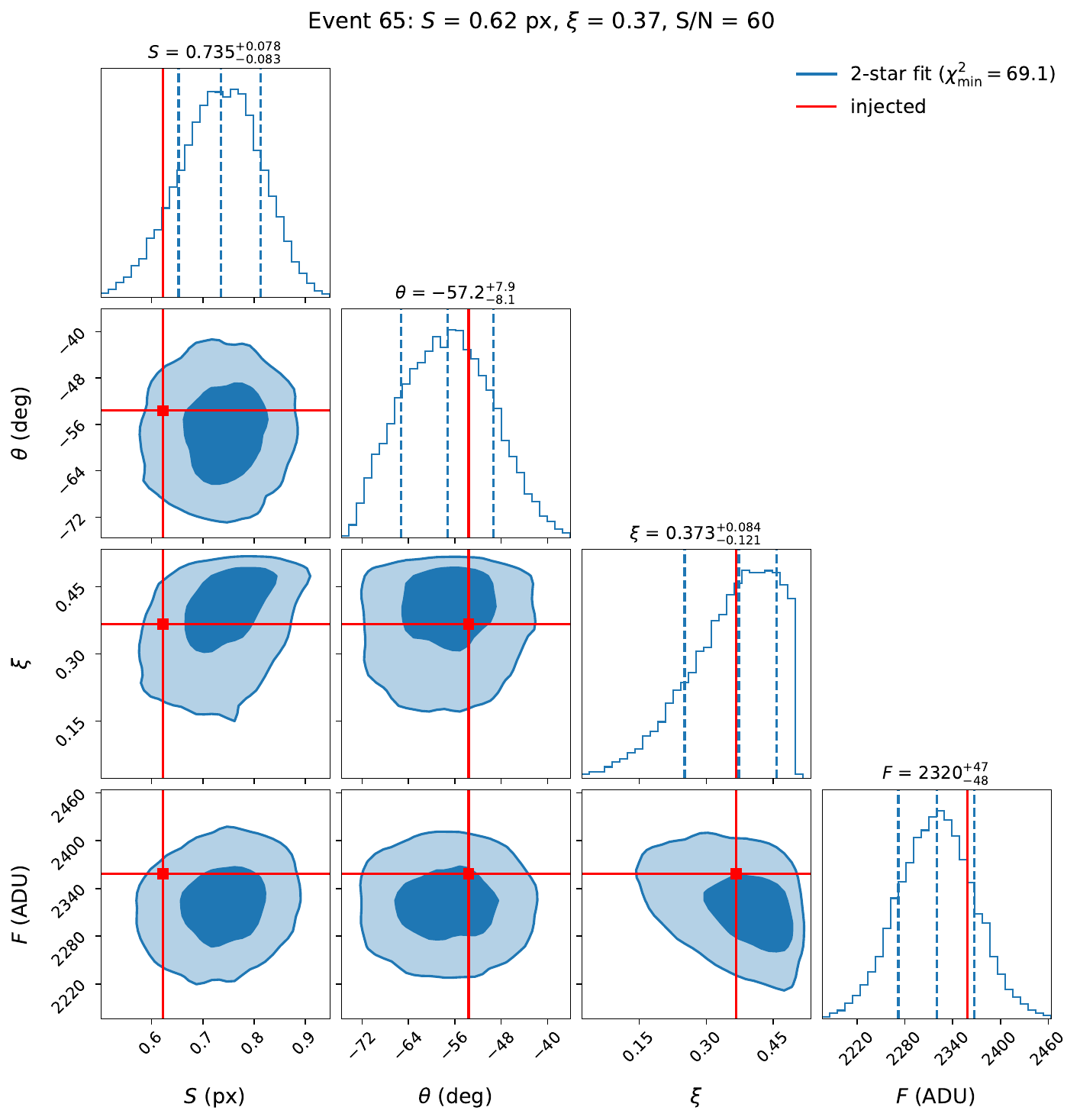}
\caption{Posterior distributions of the 2-star best-fit model for the 2-stars system (event 65/100). This example represents one of the degenerate cases where the algorithm ends up in a completely inaccurate solution.}
\label{fig:corner2deg}
\end{figure}



\begin{figure}[H]
\centering
\includegraphics[width=\textwidth,height=0.38\textheight,keepaspectratio]{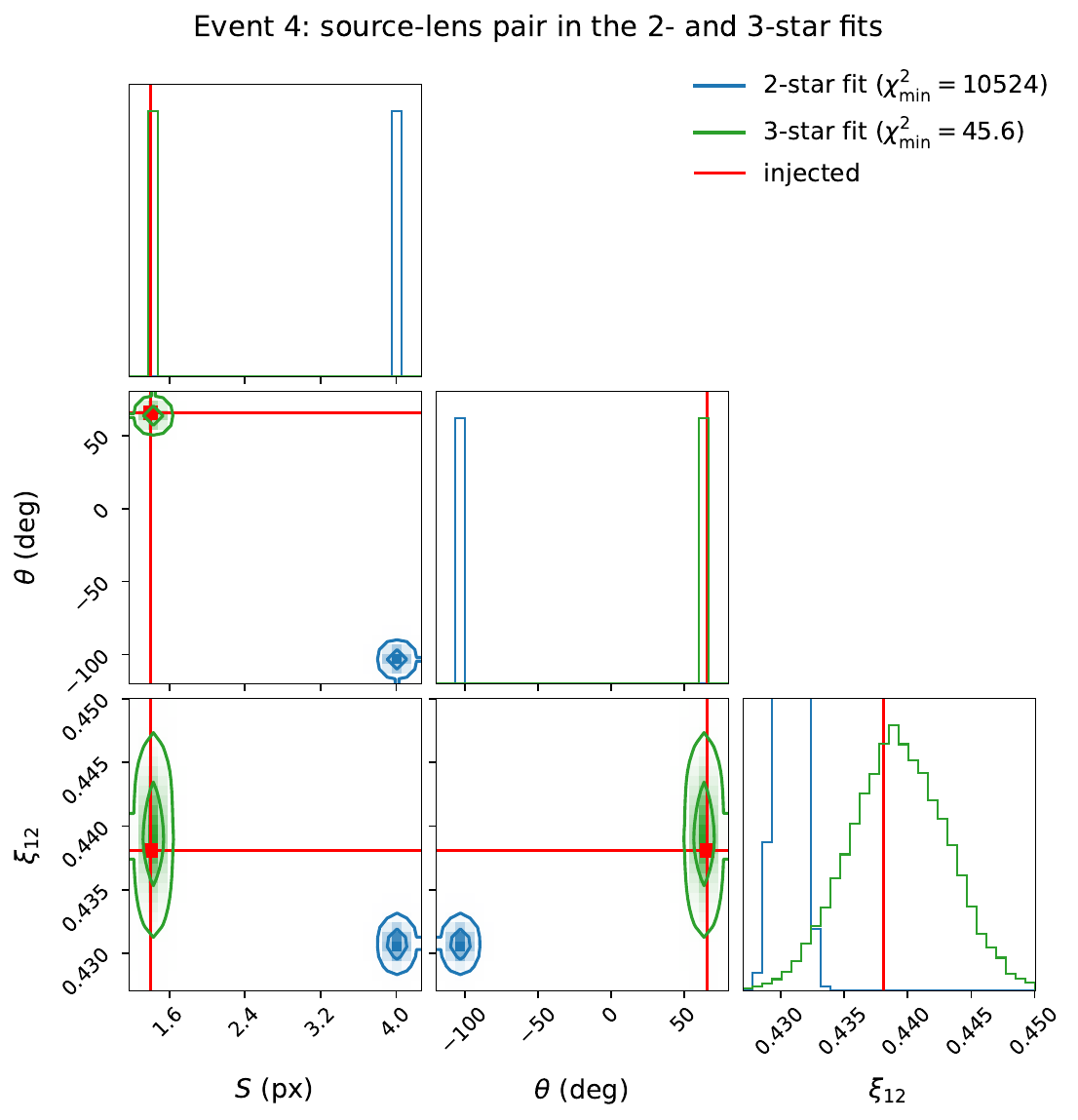}
\caption{2-star and 3-star best-fit comparison of the posterior distributions of the separation, orientation and total flux ratio for the 3-stars system (event 4/10). In this case the 3-star best-fit solution is superior for all three parameters. }
\label{fig:corner234}
\end{figure}

\begin{figure}[H]
\centering
\includegraphics[width=\textwidth,height=0.52\textheight,keepaspectratio]{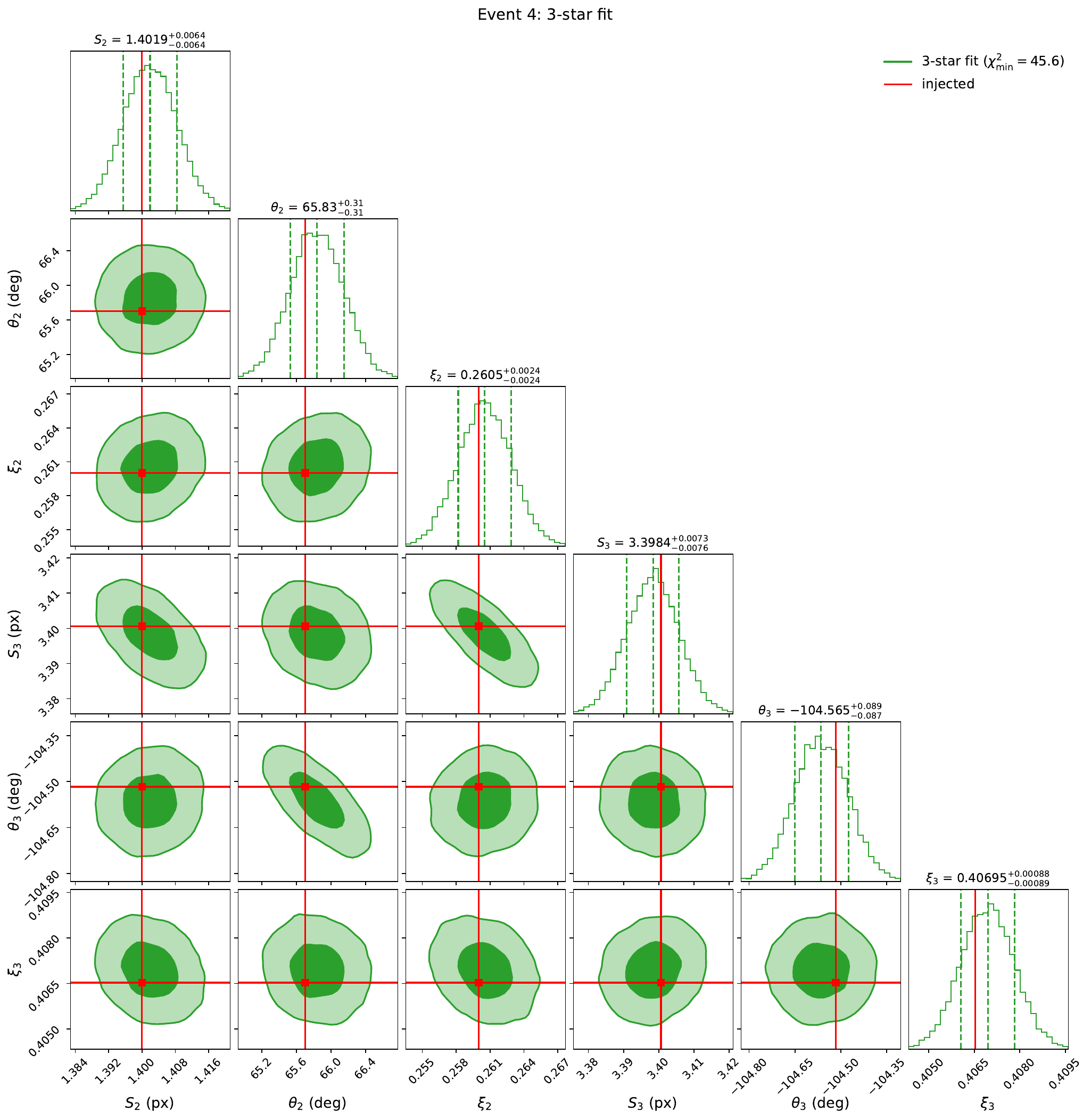}
\caption{Posterior distributions of the 3-star best-fit model for the 3-stars system (event 4/10).}
\label{fig:corner34}
\end{figure}
\end{appendix}

\label{LastPage}
\end{document}